\documentclass[letterpaper,journal]{IEEEtran}
\usepackage{amsmath,amsfonts}
\usepackage{algorithmic}
\usepackage{algorithm}
\usepackage{array}
\usepackage[caption=false,font=footnotesize]{subfig}
\usepackage{textcomp}
\usepackage{stfloats}
\usepackage{url}
\usepackage{verbatim}
\usepackage{graphicx}
\usepackage{cite}
\usepackage{empheq}

\newtheorem{theorem}{Theorem}
\newtheorem{lemma}{Lemma}
\newtheorem{proposition}{Proposition}
\newtheorem{corollary}{Corollary}
\newtheorem{assumption}{Assumption}
\newtheorem{definition}{Definition}

\begin{document}

\title{Layer-Importance-Aware AI Model Downloading\\ in Wireless Networks}

\author{Zhimiao Guo, Qiyuan Chen, Guanqiao Qu,~\IEEEmembership{Graduate Student Member,~IEEE,} Tao Li, Kaibin Huang,~\IEEEmembership{Fellow,~IEEE,} Xianhao Chen,~\IEEEmembership{Member,~IEEE}
\thanks{The work was supported in part by the Research Grants Council of Hong Kong under Grant 27213824, Grant 17207826, and Grant CRS HKU702/24.}
        
\thanks{Zhimiao Guo, Qiyuan Chen, Guanqiao Qu, Tao Li, Kaibin Huang and Xianhao Chen are with the Department of Electrical and Computer Engineering, The University of Hong Kong, Hong Kong SAR, China (email: u3012818@connect.hku.hk; qiyuanchen@connect.hku.hk; gqqu@eee.hku.hk; litao@eee.hku.hk; huangkb@hku.hk; xcheneee@hku.hk).}%
}

\AddToHookNext{shipout/foreground}{%
  \put(0,-767){\makebox[\paperwidth][c]{\parbox{\textwidth}{\centering\footnotesize
  This work has been submitted to the IEEE for possible publication.\\
  Copyright may be transferred without notice, after which this version may no longer be accessible.}}}%
}
\maketitle

\begin{abstract}
As AI models proliferate, wireless AI model downloading becomes a key enabler of edge intelligence. However, efficient model delivery over capacity-limited wireless networks remains a fundamental challenge. Recognizing that different model layers contribute unequally to inference accuracy, this paper studies layer-importance-aware multi-user AI model downloading over wireless networks. We first theoretically quantify the accuracy degradation induced by layer-wise transmission distortion, and leverage this metric to formulate accuracy-oriented resource allocation problems under bandwidth, power, and latency constraints. We then develop analog and digital transmission schemes for both AWGN and Rayleigh fading channels. For AWGN channels, the resulting problems for both schemes admit closed-form optimal solutions; for Rayleigh fading, we further design a threshold-based SNR control strategy to handle channel uncertainty, yielding an optimal solution for the analog scheme and a heuristic solution for the digital scheme. Experimental results show that the proposed framework significantly improves inference accuracy over conventional baselines under the same communication budget.
\end{abstract}


\section{Introduction}
\label{sec:sec1}
\IEEEPARstart{T}{raditional} cloud AI mainly relies on computation offloading to remote clouds, which may incur excessive latency and raise privacy concerns~\cite{co-infer,on-device}. These limitations have driven the rise of edge and on-device intelligence~\cite{on-device-ai,autodrive,Video}. As on-device intelligence proliferates, a fundamental research challenge arises: \textit{how to efficiently download AI models to users over wireless networks}. The urgency of this challenge is underscored by stringent application requirements and the ever-growing size of AI models~\cite{latency, llmchallenge}. For instance, 3GPP specifies a 1-second model download requirement for several AI/ML services, yet models used in such applications often exceed 100~MBytes~\cite{3gpp}. The challenge is further exacerbated by capacity-limited wireless fading channels, especially for users with unfavorable channel conditions~\cite{reuse}. Traditional error-free transmission combats unreliability via low code rate and retransmissions~\cite{URLLC}, but such conservative designs conflict with real-time AI service requirements and consume excessive spectrum bandwidth. Fortunately, AI model downloading need \textit{not} be error-free: a model can still retain acceptable performance even when its parameters are corrupted~\cite{robustness}, as evidenced by the success of pruning and quantization methods~\cite{pruning, quantize}. This observation suggests a paradigm shift in model downloading: optimizing communication resources directly for inference accuracy, rather than minimizing bit errors as in conventional data transmission~\cite{task-oriented, task-ori1}.

However, despite extensive research on communication efficiency in edge AI, efficient wireless model downloading remains largely unexplored. On the communication side, existing edge-AI resource allocation schemes often target feature or gradient transmission and do not address how limited wireless resources should be allocated to \textit{pre-trained model parameters} to preserve \textit{inference accuracy}. On the machine learning side, existing studies typically quantify the effect of parameter distortion through indirect surrogates such as logit space perturbation, without explicitly characterizing its impact on \textit{inference accuracy} (e.g., top-$1$ accuracy). Thus, directly adopting these surrogates as optimization objectives will result in suboptimal resource allocation. Moreover, even these studies consider only the effect of parameter distortion (e.g., quantization), rather than connecting communication quantities, such as signal-to-noise ratio (SNR) or bit error probability, to inference quality. Consequently, two fundamental questions remain open:

\begin{itemize}
    \item[\textbf{Q1:}] \textit{Can the relationship between transmission distortion and inference accuracy be characterized, so that model downloading can be optimized directly with respect to inference accuracy?}
    
    \item[\textbf{Q2:}] \textit{Based on such a characterization, how should wireless resources be optimally allocated to maximize inference accuracy for AI model downloading?}
\end{itemize}

To answer these two questions, this paper studies layer-importance-aware AI model downloading in wireless networks. The key insight is that different layers can contribute very unequally to the final model performance~\cite{HAWQ,AdaptiveQ,MP}, and thus wireless resources should be preferentially invested in the layers that matter most. To the best of our knowledge, this paper is the first to explicitly characterize the effects of layer-wise transmission distortion on inference accuracy (i.e., \textbf{Q1}) and to develop an accuracy-oriented resource allocation framework for model downloading (i.e., \textbf{Q2}). Specifically, we first establish a layer-wise metric for accuracy degradation under both analog and digital transmission schemes. Based on this formulation, we develop accuracy-oriented resource allocation schemes for both analog and digital transmissions under AWGN and Rayleigh fading channels subject to bandwidth, power, and deadline constraints. The main contributions of this paper are summarized as follows.
\begin{itemize}
    \item We propose a layer-importance-aware model downloading framework in multi-user systems, formulated as an accuracy degradation minimization problem under latency, bandwidth, and average-power constraints.

    \item We analytically characterize the impact of layer-wise transmission distortions on inference accuracy by deriving a tractable layer-wise accuracy degradation metric.

    \item Based on the derived accuracy metric, we instantiate the proposed framework with analog and digital transmission schemes over AWGN channels. For both cases, the original problems are equivalently transformed into convex formulations, and the closed-form optimal solutions are derived. 
    
    \item We further extend the framework to Rayleigh fading channels via a threshold-based SNR control strategy that efficiently handles channel dynamics. Under this setting, we develop an optimal solution for analog schemes and a heuristic solution for digital schemes.

    \item Simulation results show that the proposed framework significantly improves inference accuracy over conventional baselines, with particularly large gains under resource-constrained scenarios (e.g., up to 39.3\% accuracy improvement under the same communication budget). The results also suggest that analog schemes generally outperform digital schemes for model downloading in resource-constrained regimes.
\end{itemize}

The remainder of this paper is organized as follows. Section \ref{sec:sec2} reviews the related work. Section \ref{sec:sec3} presents the system model and formulates the layer-importance-aware resource allocation. Section \ref{sec:sec4} characterizes the relationship between layer-wise transmission distortion and inference accuracy. Sections \ref{sec:sec5} and \ref{sec:sec6} develop resource allocation strategies over AWGN and Rayleigh fading channels, respectively, for analog and digital transmissions. Section \ref{sec:sec7} evaluates the proposed framework under various network settings, and Section \ref{sec:sec8} concludes the paper.

\section{Related Work}
\label{sec:sec2}

\noindent \textbf{Communication-efficient Edge Intelligence.} A number of communication paradigms have been developed for edge intelligence, including federated learning~\cite{fl}, split learning~\cite{sl}, split inference~\cite{co-infer,split-infer}, and task-oriented communication~\cite{task-oriented,task-ori1,joint-design}. A common theme of these works is that communications should be co-designed with underlying learning or inference objectives, rather than optimized purely for conventional metrics such as rate or bit-error probability. Despite this, most of these studies mainly focus on the exchange of inference- or training-related information, such as intermediate features, gradients, or model updates, rather than on the direct delivery of pre-trained AI models for \textit{inference accuracy}. 

\noindent \textbf{Wireless AI Model Delivery.} Prior works have investigated AI model delivery in wireless and edge networks from different perspectives, including model caching and model downloading~\cite{MEILLM}. Edge model caching reduces access latency by proactively storing popular models at edge servers~\cite{trimcaching}, while model downloading schemes aim to reduce latency and bandwidth costs upon model delivery~\cite{reuse,insitu}. The most related work is \cite{PASAR}, in which Zhou et al. designed a parameter-sensitivity-aware retransmission protocol for AI model downloading, demonstrating that delivery efficiency can be improved by treating parameter packets differently according to their importance. Nevertheless, this work considers only packet-level retransmissions for a single user; it neither formulates a multi-user wireless resource allocation problem nor explicitly links transmission distortion to final inference accuracy.

\noindent \textbf{Analysis of Model Parameter Sensitivity.} Another relevant line of research concerns the non-uniform sensitivity of neural networks. Prior studies have shown that different layers or parameters can contribute unequally to model performance~\cite{HAWQ,AdaptiveQ,MP}. Related observations also underlie many parameter-importance-aware pruning and quantization methods~\cite{pruning,quantize}.

While these results offer valuable engineering insights, existing work in this area focuses on model compression, quantization, or efficient inference rather than on wireless model delivery. As a result, they do not consider stochastic parameter corruptions induced by wireless channels. Moreover, existing sensitivity analyses typically characterize model degradation through indirect surrogate quantities, such as Hessian-based loss variations or logit perturbations~\cite{AdaptiveQ,HAWQ}, rather than directly approximating the resulting degradation in final inference accuracy.

\section{System Model and Problem Formulation}
\label{sec:sec3}
In this section, we present our system model in Section \ref{subsec:sec3a} and then formulate the optimization problem in \ref{subsec:sec3b}.

\subsection{System Model}
\label{subsec:sec3a}
\begin{figure}[t]
  \centering
  \includegraphics[width=\linewidth]{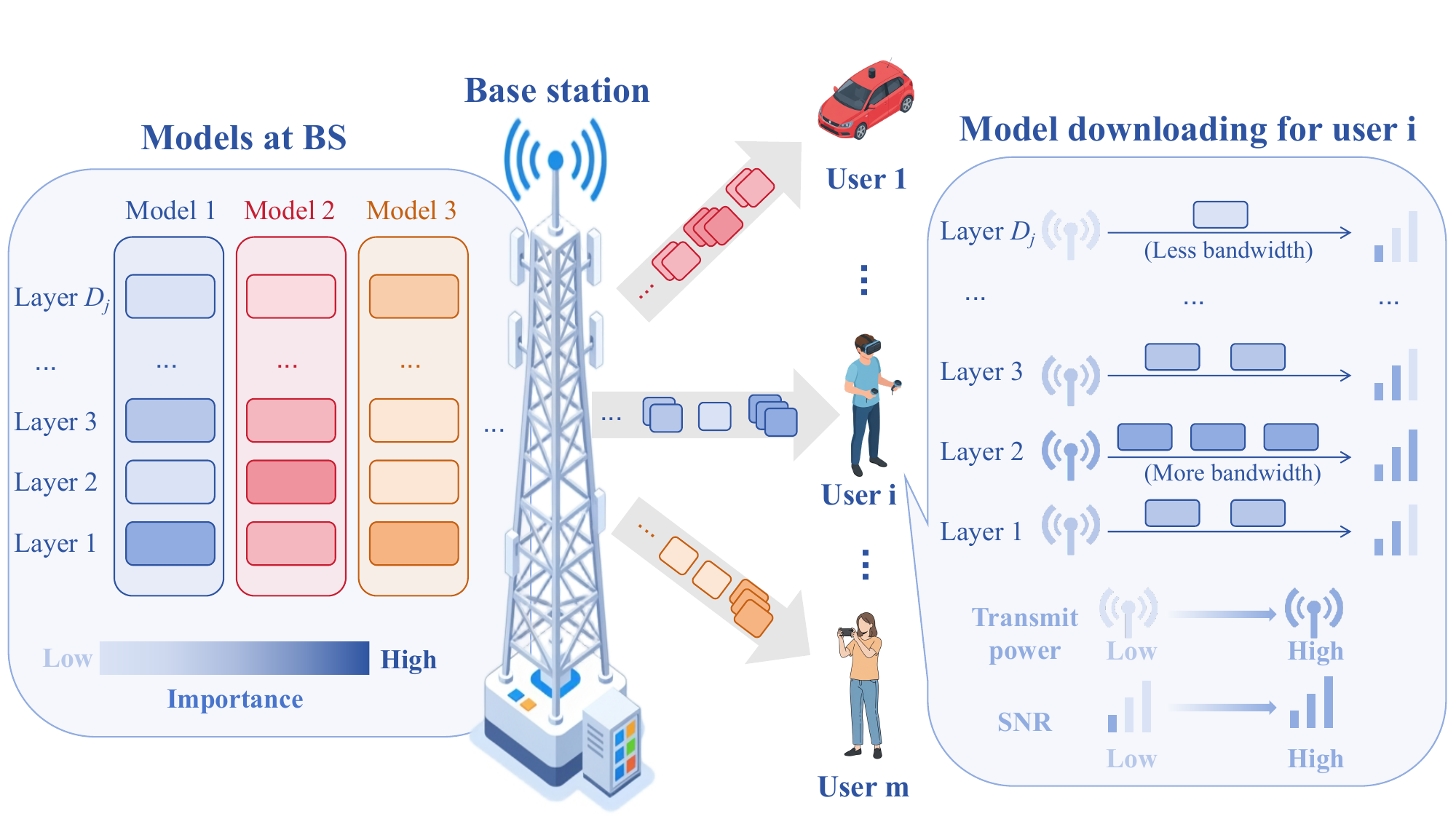}
  \caption{The proposed model downloading framework, which judiciously determines transmit power and bandwidth allocation according to layer importance.}
  \label{fig:system_model}
  \vspace{-4mm}
\end{figure}

Consider a wireless network consisting of one BS (base station) and $m$ UEs (user equipments), as shown in Fig.~\ref{fig:system_model}. Each UE requests to download an AI model from the BS for its own task execution. BS serves multiple UEs simultaneously, each of which may request different models.\footnote{Our scheme can also be extended to the download of only a portion of a model, i.e., a subset of its parameters.} We denote the number of layers in the model requested by the $i$-th UE as $D_i$, and the number of parameters in its $j$-th layer as $N_{i,j}$. To characterize heterogeneous latency requirements, let \(t_i\) denote the transmission deadline of the \(i\)-th UE. Without loss of generality, the UEs are indexed in ascending order of their deadlines, i.e., $t_1 \le t_2 \le \cdots \le t_m$. 

Due to the stringent latency and bandwidth constraints, it is generally infeasible to ensure error-free model transmission for all UEs. Therefore, instead of pursuing error-free delivery, the BS needs to judiciously allocate limited communication resources to control model accuracy, taking into account the importance of model layers. For practical implementations and performance comparison, we study both \textit{analog} and \textit{digital} transmission schemes. Analog transmission has been shown to be highly effective for machine learning tasks, which are inherently tolerant to transmission errors and noise~\cite{liu2020wireless}. Digital transmission, by contrast, is more compatible with existing mobile networks. Let \(c_{i,j}\) denote the average number of real-valued symbols required for one transmission of one parameter in layer \((i,j)\) (the $j$-th layer of user $i$). Since one complex
symbol contains two real-valued dimensions, the symbol budget over duration \(t\) and bandwidth \(B\) is \(2Bt\). Accordingly, \(c_{i,j}=1\) for analog
transmission, while for digital transmission with \(b_{i,j}\)-bit quantization and \(M_{i,j}\)-QAM, $c_{i,j}=\frac{2b_{i,j}}{\log_2(M_{i,j})}$. The important notations are summarized in Table \ref{tab:notations}.

\begin{table}[!t]
\caption{Summary of Important Notations}
\label{tab:notations}
\centering
\renewcommand{\arraystretch}{1.05}
\setlength{\tabcolsep}{3pt}
\begin{tabular*}{\columnwidth}{
@{\extracolsep{\fill}}
c
p{0.76\columnwidth}
@{}
}
\hline
Symbol & Description \\
\hline

$i,j,k$
& Indices of UEs, model layers, and transmission intervals \\

$m$
& Number of UEs\\

$D_i$
& Number of layers in the model requested
by UE $i$\\

$N_{i,j}$
& Number of parameters in layer $(i,j)$ \\

$t_i,\tau_k$
& Downloading deadline of UE $i$ and duration of interval $k$,
where $\tau_k=t_k-t_{k-1}$ \\

$B,B_{i,j,k}$
& Total system bandwidth and bandwidth allocated to layer
$(i,j)$ during interval $k$ \\

$c_{i,j}$
& Number of real-valued symbols required to represent one
parameter of layer $(i,j)$ \\

$T_{i,j}(\mathbf B)$
& Equivalent number of transmissions per parameter for
layer $(i,j)$ \\

$P_{i,j},\bar P$
& Transmit power allocated to layer $(i,j)$ and average
transmit-power budget of the BS \\

$r_i$
& Weight assigned to UE $i$ \\

$\Delta\mathrm{acc}_i$
& Accuracy degradation of UE $i$ relative to error-free
model \\

$\mathrm{LSNR}_{i,j}$
& Layer signal-to-noise ratio of layer $(i,j)$ \\

$\alpha_{i,j},\beta_{i,j}$
& Perturbation propagation and accuracy sensitivity
coefficients of layer $(i,j)$ \\

$P_{b,i,j},\zeta_{i,j}$
& Bit-error probability and coefficient mapping BER to
inverse LSNR for layer $(i,j)$ \\

$h_i,\sigma_{h_i}^{2}$
& AWGN channel gain and Rayleigh channel-gain variance of UE $i$, respectively \\

$\sigma_i^2$
& Noise variance of UE $i$ \\

$\gamma_{i,j}^{\mathrm{tot}}$
& Effective combined SNR of layer $(i,j)$ \\

$\bar{\gamma}_{i,j}$
& Average received SNR per transmission for layer $(i,j)$ \\

$\Gamma_{i,j}$
& Target accumulated-SNR threshold for layer $(i,j)$ \\

\hline
\end{tabular*}
\end{table}

\subsection{Problem Formulation}
\label{subsec:sec3b}
Based on the system model, we now formulate a unified resource allocation problem for multi-user model downloading, where the BS jointly allocates bandwidth and transmit power to minimize weighted accuracy degradation. 
Let \(B_{i,j,k}\) denote the bandwidth allocated to layer \((i,j)\) during interval \((t_{k-1},t_k]\), with $\tau_k = t_k - t_{k-1}$ being the span of the $k$-th interval. 
To enhance the received quality of layer $(i,j)$, the BS can allocate additional resources for it. Under ideal Nyquist signaling, the equivalent average number of transmissions for layer $(i,j)$ can be expressed as:
\begin{equation}
\label{eq:T_B_map}
T_{i,j}(\mathbf{B}) = \frac{1}{c_{i,j}N_{i,j}} \sum_{k=1}^{i} 2B_{i,j,k}\tau_k,
\end{equation}
where $c_{i,j}$ depends on the mode (digital or analog transmissions), as detailed previously, and $\mathbf{B}$ is the collection of $B_{i,j,k}$. Here, the summation upper limit is $i$ because the $i$-th UE must complete model delivery before deadline $t_i$, restricting layer $(i,j)$ to occupy bandwidth within the first $i$ intervals. Moreover, every parameter of layer $(i,j)$ must be delivered at least once (i.e., $T_{i,j}\geq 1$), which introduces the following constraint:
\begin{equation}
\label{eq:T_min_constraint}
T_{i,j}(\mathbf{B}) \ge 1, \ \ \ \forall i=1,\dots,m; j=1,\dots,D_i.
\end{equation}

Since the system bandwidth is limited to \(B\), the bandwidth allocated in each interval cannot exceed the available spectrum, i.e.,
\begin{equation}
\label{eq:B_slot_constraint}
    \sum_{i=k}^{m}\sum_{j=1}^{D_i} B_{i,j,k} \leq B,
    \qquad \forall k=1,\dots,m,
\end{equation}
where the summation starts from $i=k$ as the layers whose deadlines fall at or after $t_k$ can still be scheduled in interval $k$.

Furthermore, the base station is subject to an average power constraint. Since layer \((i,j)\) occupies
\(\sum_{k=1}^{i} 2B_{i,j,k}\tau_k\) symbols in total, the corresponding average power constraint is given by
\begin{equation}
\label{eq:power_constraint_B}
\frac{
\displaystyle
\sum\nolimits_{i=1}^{m}\sum\nolimits_{j=1}^{D_i}\sum\nolimits_{k=1}^{i}
2B_{i,j,k}\tau_k P_{i,j}
}{
\displaystyle
\sum\nolimits_{i=1}^{m}\sum\nolimits_{j=1}^{D_i}\sum\nolimits_{k=1}^{i}
2B_{i,j,k}\tau_k
}
\le \bar{P},
\end{equation}
where \(P_{i,j}\) is the transmit power allocated to layer \((i,j)\), and $\bar{P}$ is the average power budget.

Finally, we formulate the optimization problem of bandwidth and power allocation to minimize the weighted total accuracy degradation under resource and latency constraints:
\begin{align}
    \mathcal{P} 1 : \quad
    \min_{\mathbf{B},\mathbf{P}} \quad
    &\frac{\sum_{i=1}^{m} r_i \,\Delta acc_i(\mathbf{B}_i,\mathbf{P}_i)}
    {\sum_{i=1}^{m} r_i} \nonumber\\
    \text{s.t.}\quad
    &\eqref{eq:T_min_constraint}\, -\, \eqref{eq:power_constraint_B}, \nonumber\\
    & B_{i,j,k}\ge 0,\; P_{i,j}\ge 0,  \label{eq:nonneg_BP}
\end{align}

where \(r_i\) denotes the weighting factor of the \(i\)-th UE, $\mathbf{B}$ and $\mathbf{P}$ collect all bandwidth and power allocation variables, respectively. \(\Delta acc_i(\mathbf{B}_i,\mathbf{P}_i)\) denotes the resulting accuracy degradation (compared with error-free transmissions) of the \(i\)-th UE under the adopted bandwidth and power allocation.

To optimize $\mathcal{P}1$, we must derive the expression of $\Delta acc_i(\mathbf{B}_i,\mathbf{P}_i)$ by understanding how errors in layer-specific parameters influence inference accuracy, which will be developed in the next section.

\section{Characterization of Accuracy Degradation}
\label{sec:sec4}
In this section, we will investigate the relationship between parameter perturbations and final prediction quality, thereby providing an analytical expression of \(\Delta acc_i(\mathbf{B}_i,\mathbf{P}_i)\) in $\mathcal{P}1$. Prior work \cite{AdaptiveQ} only analyzes distortion in the logit space, without providing a direct expression of final inference accuracy. Moreover, their expression is not linked to transmission quality. To address this gap, we will directly show the effects of parameter transmission distortion on final inference accuracy. 

\subsection{Theoretical Analysis}

Consider a DNN with $D$ layers and parameter set $\mathbf{w}=\{w_1,w_2,\dots,w_D\}$, where $w_l\in\mathbb{R}^{d_l}$ denotes the parameter vector of the $l$-th layer. Let $\Delta w_l\in\mathbb{R}^{d_l}$ be the perturbation on the $l$-th layer parameters, and $f(x;\mathbf{w})\in\mathbb{R}^{F}$ denote the output logits for an input sample $x$. For notational simplicity, we define
\begin{equation}
f_0 = f(x;\mathbf{w}).
\end{equation}

The perturbed logits can be expressed by the second-order Taylor expansion with higher-order terms
\begin{equation}
\label{eq:deltaf}
\hat f = f_0 + \sum_{l=1}^{D} J_l \Delta w_l + \frac{1}{2}\sum_{l=1}^{D}\sum_{q=1}^{D}\Delta w_l^T G_{l,q}\Delta w_q + o(\|\Delta w\|^2),
\end{equation}
where $J_l=\partial f/\partial w_l \in \mathbb{R}^{F\times d_l}$ is the Jacobian from the $l$-th layer parameters to the logits, and $G_{l,q}$ denotes the corresponding second-order derivative block. The cross term $\Delta w_l^T G_{l,q}\Delta w_q$ for $l\neq q$ characterizes the interaction between perturbations from different layers in the nonlinear propagation of the network, while the case $l=q$ corresponds to the quadratic self-interaction of the $l$-th layer perturbation.

Since the classification accuracy (e.g., top-1 accuracy) is not differentiable, we introduce a locally smoothed surrogate response $A(\cdot)$ mapped from the logit space. The function $A(\cdot)$ is used only for local sensitivity analysis and for motivating the proposed metric; the corresponding coefficients are estimated empirically in practice. Define the accuracy variation induced by perturbations as \(\Delta A = A(\hat f)-A(f_0).\)
Let \(\nabla A(f_0)\) and \(H\) denote the gradient and Hessian of \(A(\cdot)\) with respect to the logits, both evaluated at \(f_0\), respectively. We make the following assumptions to derive the accuracy~\cite{USWIM, OPB}.
\begin{assumption}
\label{assump:diff}
The performance response $A(\cdot)$ is twice continuously differentiable in a neighborhood of $f_0$.
\end{assumption}
\begin{assumption}
\label{assump:small}
The perturbation in each layer is sufficiently small compared with the original model parameters.
\end{assumption}

\begin{assumption}
\label{assump:indep}
The perturbations in different layers are zero-mean and mutually independent.
\end{assumption}

Under Assumptions~\ref{assump:diff}--\ref{assump:indep}, the expected accuracy degradation admits the following second-order approximation.

\begin{theorem}[Second-order approximation of expected accuracy degradation]
\label{lem:main_metric}
Under Assumptions~\ref{assump:diff}--\ref{assump:indep}, the expected accuracy degradation can be approximated as
\begin{equation}
\label{eq:lemma_main}
E[\Delta A] = \frac{1}{2}\sum_{l=1}^{D} \mathrm{tr}\!\left( \left(M_l + J_l^T H J_l\right)\Sigma_l \right),
\end{equation}
where
\begin{equation}
\Sigma_l = E[\Delta w_l\Delta w_l^T]
\end{equation}
is the perturbation covariance of the $l$-th layer, and
\begin{equation}
\label{eq:Mi}
M_l = \sum_{k=1}^{F}\nabla A_{(k)}\,G_{l,l}^{(k)}
\end{equation}
collects the second-order self-interaction terms caused by the nonlinear mapping from the $l$-th layer parameters to the logits.
\end{theorem}

\begin{IEEEproof}
Let $\delta f=\hat f-f_0$. By the second-order expansion of
$A(\cdot)$ around $f_0$, we have
\begin{equation}
\mathbb{E}[\Delta A]
=
\nabla A(f_0)^T\mathbb{E}[\delta f]
+
\frac{1}{2}\mathbb{E}\!\left[\delta f^T H\delta f\right]
+o(\|\Delta w\|^2).
\end{equation}
According to \eqref{eq:deltaf}, define
\begin{equation}
\delta f^{(1)}=\sum_{l=1}^{D}J_l\Delta w_l,
\qquad
\delta f^{(2)}=
\frac{1}{2}\sum_{l=1}^{D}\sum_{q=1}^{D}
\Delta w_l^T G_{l,q}\Delta w_q,
\end{equation}
such that
$\delta f=\delta f^{(1)}+\delta f^{(2)}+o(\|\Delta w\|^2)$.
Retaining only terms up to second order gives
\begin{equation}
\begin{aligned}
\mathbb{E}[\Delta A]
={}&\nabla A(f_0)^T\mathbb{E}[\delta f^{(1)}]
+\nabla A(f_0)^T\mathbb{E}[\delta f^{(2)}]\\
&+\frac{1}{2}\mathbb{E}\!\left[
(\delta f^{(1)})^T H\delta f^{(1)}
\right]+o(\|\Delta w\|^2).
\label{eq:proof_main_expansion}
\end{aligned}
\end{equation}

By Assumption~\ref{assump:indep},
$\mathbb{E}[\Delta w_l]=0$, and hence
$\mathbb{E}[\delta f^{(1)}]=0$.
Moreover, the zero-mean and mutually independent perturbations
eliminate all cross-layer terms with $l\neq q$. Therefore,
\begin{equation}
\begin{aligned}
\nabla A(f_0)^T\mathbb{E}[\delta f^{(2)}]
&=\frac{1}{2}\sum_{l=1}^{D}
\mathbb{E}\!\left[\Delta w_l^T M_l\Delta w_l\right],\\
\mathbb{E}\!\left[(\delta f^{(1)})^T H\delta f^{(1)}\right]
&=\sum_{l=1}^{D}
\mathbb{E}\!\left[\Delta w_l^T J_l^T HJ_l\Delta w_l\right].
\end{aligned}
\end{equation}
Substituting these expressions into
\eqref{eq:proof_main_expansion} yields
\begin{equation}
\mathbb{E}[\Delta A]
=\frac{1}{2}\sum_{l=1}^{D}
\mathbb{E}\!\left[
\Delta w_l^T\left(M_l+J_l^T HJ_l\right)\Delta w_l
\right]+o(\|\Delta w\|^2).
\end{equation}
Finally, using
$\mathbb{E}[x^TAx]=\mathrm{tr}(A\mathbb{E}[xx^T])$
and $\Sigma_l=\mathbb{E}[\Delta w_l\Delta w_l^T]$, we obtain
\begin{equation}
\mathbb{E}[\Delta A]
=\frac{1}{2}\sum_{l=1}^{D}
\mathrm{tr}\!\left[
\left(M_l+J_l^T HJ_l\right)\Sigma_l
\right]+o(\|\Delta w\|^2).
\end{equation}
Neglecting the higher-order term under
Assumption~\ref{assump:small} completes the proof.
\end{IEEEproof}

Theorem~\ref{lem:main_metric} shows that the effect of layer-wise noise contains two additive components. The term $J_l^T H J_l$ captures how logit perturbation affects the final performance response, while $M_l$ reflects the additional contribution introduced by the nonlinear propagation of the neural network itself. For a fully linear network, the latter term vanishes, i.e., $M_l=0$.

Inspired by the notion of signal-to-noise ratio in communication systems, we define the layer signal-to-noise ratio (LSNR) as follows. This metric offers a convenient means of mapping communication quality to the final accuracy, as detailed in Subsection \ref{subsec:mapping}.

\begin{definition}[Layer signal-to-noise ratio]
\label{def:lsnr}
The layer signal-to-noise ratio (LSNR) of the $l$-th layer is defined as
\begin{equation}
\label{eq:LSNR}
LSNR_l
=
\frac{E[\|w_l\|^2]}{E[\|\Delta w_l\|^2]}
=
\frac{E[\|w_l\|^2]}{\mathrm{tr}(\Sigma_l)}.
\end{equation}
\end{definition}

Based on Theorem~\ref{lem:main_metric}, the expected accuracy degradation can be further rewritten into a layer-wise additive form.

\begin{corollary}[Layer-wise additive approximation]
\label{cor:main_metric}
Under Assumptions~\ref{assump:diff}--\ref{assump:indep}, the expected accuracy degradation can be approximately expressed as
\begin{equation}
\label{eq:corollary_main}
E[\Delta A]
=
\sum_{l=1}^{D}
\beta_l \alpha_l \frac{1}{LSNR_l},
\end{equation}
where
\begin{equation}
\label{eq:beta}
\beta_l = \frac{ \mathrm{tr}\!\left( (M_l + J_l^T H J_l)\Sigma_l \right) }{ 2 \mathrm{tr}(J_l^T J_l\Sigma_l) },
\end{equation}
is the sensitivity coefficient of the $l$-th layer, and
\begin{equation}
\label{eq:alpha_tilde}
\alpha_l = \frac{ \mathrm{tr}(J_l^T J_l\Sigma_l)\,E[\|w_l\|^2] }{ \mathrm{tr}(\Sigma_l) },
\end{equation}
is the perturbation propagation coefficient.
\end{corollary}

\begin{IEEEproof}
Starting from Theorem~\ref{lem:main_metric}, we have
\begin{equation}
E[\Delta A] = \frac{1}{2}\sum_{l=1}^{D} \mathrm{tr}\!\left( (M_l + J_l^T H J_l)\Sigma_l \right).
\end{equation}
For each layer, multiply and divide the $l$-th term by $\mathrm{tr}(J_l^T J_l\Sigma_l)$ and $\mathrm{tr}(\Sigma_l)$ to obtain
{\thinmuskip=1mu \medmuskip=1mu \thickmuskip=2mu
\begin{equation}
\begin{aligned}
E[\Delta A] &= \frac{1}{2}\sum_{l=1}^{D} \frac{ \mathrm{tr}\!\left( (M_l + J_l^T H J_l)\Sigma_l \right) }{ \mathrm{tr}(J_l^T J_l\Sigma_l) } \cdot \frac{
\mathrm{tr}(J_l^T J_l\Sigma_l) }{ \mathrm{tr}(\Sigma_l) } \cdot \mathrm{tr (\Sigma_l)}.
\end{aligned}
\end{equation}}
Using the definition of $LSNR_l$ in \eqref{eq:LSNR}, we further derive 
\begin{equation}
\mathrm{tr}(\Sigma_l) = E[\|w_l\|^2]\frac{1}{LSNR_l}.
\end{equation}
Substituting the above relation into the previous expression yields
\begin{equation}
E[\Delta A] = \sum_{l=1}^{D} \beta_l \alpha_l \frac{1}{LSNR_l},
\end{equation}
where $\beta_l$ and $\alpha_l$ are defined in \eqref{eq:beta} and \eqref{eq:alpha_tilde}, respectively. This completes the proof.
\end{IEEEproof}

Corollary~\ref{cor:main_metric} provides a compact interpretation of the expected performance degradation. Specifically, $\beta_l$ characterizes the sensitivity of the performance response to unit logit perturbation energy, while $\alpha_l$ measures how efficiently the perturbation injected into the $l$-th layer propagates to the logit space. Therefore, the expected performance degradation is jointly determined by the layer sensitivity $\beta_l$, the perturbation propagation coefficient $\alpha_l$, and the layer-wise noise level measured by $LSNR_l$.

It is worth noting that both $\beta_l$ and $\alpha_l$ are invariant to a uniform scaling of the perturbation covariance, provided that the covariance shape remains unchanged and only the perturbation amplitude varies. Therefore, for a fixed perturbation pattern, these two coefficients mainly characterize the intrinsic sensitivity of the model, while the noise magnitude is explicitly captured by $LSNR_l$.

\subsection{Mapping from Communication Quality to Inference Accuracy}
\label{subsec:mapping}

Based on the previously derived accuracy, this subsection establishes how communication quality is mapped to the corresponding inverse LSNR and thus inference accuracy under different transmission modes. Since inference accuracy depends on LSNR according to Corollary \ref{cor:main_metric}, we will focus on mapping SNR to LSNR below.

\subsubsection{Analog Transmissions}

For analog transmission, the resulting LSNR is determined by the effective received SNR after retransmission and combining. For the \(j\)-th layer of the \(i\)-th UE, we use \(\gamma_{i,j}^{\mathrm{tot}}\) to denote the effective SNR of one parameter. In general, \(\gamma_{i,j}^{\mathrm{tot}}\) is a random variable with a certain distribution; it reduces to a constant only in special cases such as deterministic AWGN channels.

\begin{proposition}
[Analog communication-to-LSNR mapping]
\label{lemma:analog_mapping}
For analog transmission, the inverse LSNR of the \(j\)-th layer of the \(i\)-th UE is given by
\begin{equation}
\label{eq:analog_mapping_general}
    \frac{1}{LSNR_{i,j}} = \mathbb{E}\!\left[\frac{1}{\gamma_{i,j}^{\mathrm{tot}}}\right],
\end{equation}
where the expectation is taken over the distribution of the effective combined SNR \(\gamma_{i,j}^{\mathrm{tot}}\).
\end{proposition}

\begin{IEEEproof}
For a parameter $w$ transmitted using analog modulation, its estimate after retransmission and combining can be expressed as $\hat w=w+n_{\mathrm{eq}}$, where $n_{\mathrm{eq}}$ is the equivalent combined noise. Hence, the reconstruction error is $e_w=\hat w-w=n_{\mathrm{eq}}$. Conditioned on the combined SNR
$\gamma^{\mathrm{tot}}$, the definition of received SNR gives
\begin{equation}
\label{eq:analog_conditional_error}
\mathbb E\!\left[e_w^2\mid\gamma^{\mathrm{tot}}\right]
=
\frac{\mathbb E[w^2]}{\gamma^{\mathrm{tot}}}.
\end{equation}
Taking the expectation over $\gamma^{\mathrm{tot}}$ and noting that the model parameter is independent of the channel, we obtain
\begin{equation}
\begin{aligned}
\mathbb E[e_w^2]
&=
\mathbb E_{\gamma^{\mathrm{tot}}}
\left[
\mathbb E\!\left[e_w^2\mid\gamma^{\mathrm{tot}}\right]
\right] \\
&=
\mathbb E[w^2]\,
\mathbb E\!\left[\frac{1}{\gamma^{\mathrm{tot}}}\right].
\end{aligned}
\end{equation}
Applying this relation to all parameters in layer $(i,j)$ and normalizing by the layer parameter energy yields
\begin{equation}
\frac{1}{LSNR_{i,j}}
=
\frac{
\mathbb E\!\left[\|\Delta\mathbf w_{i,j}\|_2^2\right]
}{
\mathbb E\!\left[\|\mathbf w_{i,j}\|_2^2\right]
}
=
\mathbb E\!\left[
\frac{1}{\gamma_{i,j}^{\mathrm{tot}}}
\right],
\end{equation}
which completes the proof.
\end{IEEEproof}

Proposition~\ref{lemma:analog_mapping} shows that, for analog transmission, the communication-to-LSNR mapping is completely determined by the distribution of the effective combined SNR at the receiver side.

\subsubsection{Digital Transmissions}
Consider a parameter uniformly quantized into a \(b\)-bit representation over the interval \([w_{\min},w_{\max}]\). Let \(q\in\{0,1,\dots,2^b-1\}\) denote its quantization index, which can be written as
\begin{equation}
\label{eq:q_binary_mapping}
    q = \sum_{k=0}^{b-1} n_k 2^k,
\end{equation}
where \(n_k \in \{0,1\}\) denotes the \(k\)-th bit, and \(k=0\) corresponds to the least significant bit. Let
\begin{equation}
\label{eq:quant_step_mapping}
    \Delta = \frac{w_{\max}-w_{\min}}{2^b-1}
\end{equation}
denote the quantization step size. Then, the parameter distortion can be directly computed from bit errors as follows.

\begin{proposition}[Digital communication-to-LSNR mapping]
\label{lemma:digital_mapping}
Consider the \(j\)-th layer of the \(i\)-th UE containing \(N_{i,j}\) quantized parameters. Suppose that all transmitted bits are independently flipped with identical bit-error probability \(P_{b,i,j}\). Then the inverse LSNR of this layer can be approximated as
\begin{equation}
\label{eq:digital_mapping_linear}
    \frac{1}{LSNR_{i,j}} \approx \zeta_{i,j} P_{b,i,j},
\end{equation}
where
\begin{equation}
    \zeta_{i,j} = \frac{ N_{i,j}\Delta^2 \sum_{k=0}^{b-1}4^k} {\mathbb{E}\!\left[\|\mathbf{w}_{i,j}\|^2\right]}
\end{equation}
is a layer-dependent coefficient determined by the quantization interval and the average parameter energy of that layer.
\end{proposition}
\begin{IEEEproof}
    See Appendix \ref{pro_pro2}.
\end{IEEEproof}

Proposition~\ref{lemma:digital_mapping} indicates that, for digital transmission, the LSNR is characterized through the bit-error probability. By incorporating the expressions of layer-wise inverse LSNR metrics into Corollary \ref{cor:main_metric}, we can quantify the accuracy degradation under both analog and digital transmission schemes.

\subsection{Empirical Estimation and Validation}
\label{subsec:empirical_estimation}

Since directly computing $\alpha_{i,j}$ and $\beta_{i,j}$ from
\eqref{eq:alpha_tilde} and \eqref{eq:beta} requires high-order model
derivatives, we estimate them offline through layer-wise perturbation
injection. The perturbations are zero-mean, follow the covariance shape of
the considered transmission errors, and remain within the local regime
required by Assumption~\ref{assump:small}. This procedure is performed only once for each model and requires neither
model retraining nor online backpropagation. The estimated coefficients can
be reused across different noise magnitudes as long as the perturbation
covariance shape remains unchanged. The estimation procedure is
summarized in Algorithm~\ref{alg:alpha_beta_estimation}. 

\begin{algorithm}[t]
\caption{Empirical Estimation of $\alpha_{i,j}$ and $\beta_{i,j}$}
\label{alg:alpha_beta_estimation}
\begin{algorithmic}[1]

\REQUIRE Model $f_i(\cdot;\mathbf w_i)$ requested by UE $i$,
calibration set $\mathcal D_{i,\mathrm{cal}}$, number of perturbations
$N_{\mathrm p}$, and local range
$[\epsilon_{\min},\epsilon_{\max}]$

\ENSURE
$\{\widehat{\alpha}_{i,j},\widehat{\beta}_{i,j}\}_{j=1}^{D_i}$

\STATE Evaluate the original logits $f_{i,0}(x)$ and accuracy
$\mathrm{Acc}_{i,0}$

\FOR{each layer $j=1,\ldots,D_i$}
    \STATE Set $S_{\alpha}=0$, $S_{\beta}=0$, and $C_{\beta}=0$

    \FOR{$n=1,\ldots,N_{\mathrm p}$}
        \STATE Inject a zero-mean perturbation into layer $(i,j)$ and
        obtain $\widehat f_{i,j}^{(n)}(x)$ and
        $\widehat{\mathrm{Acc}}_{i,j}^{(n)}$

        \STATE Compute the logit distortion
        \[
        \mathcal E_{i,j}^{(n)}
        =
        \frac{1}{|\mathcal D_{i,\mathrm{cal}}|}
        \sum_{x\in\mathcal D_{i,\mathrm{cal}}}
        \left\|
        \widehat f_{i,j}^{(n)}(x)-f_{i,0}(x)
        \right\|_2^2
        \]

        \STATE Compute
        $\Delta\mathrm{acc}_{i,j}^{(n)}
        =\mathrm{Acc}_{i,0}
        -\widehat{\mathrm{Acc}}_{i,j}^{(n)}$

        \STATE $S_{\alpha}\leftarrow
        S_{\alpha}
        +\mathcal E_{i,j}^{(n)}
        \mathrm{LSNR}_{i,j}^{(n)}$

        \IF{$\epsilon_{\min}
        \leq\Delta\mathrm{acc}_{i,j}^{(n)}
        \leq\epsilon_{\max}$}
            \STATE $S_{\beta}\leftarrow
            S_{\beta}
            +\Delta\mathrm{acc}_{i,j}^{(n)}
            /\mathcal E_{i,j}^{(n)}$
            \STATE $C_{\beta}\leftarrow C_{\beta}+1$
        \ENDIF
    \ENDFOR

    \STATE $\widehat{\alpha}_{i,j}\leftarrow
    S_{\alpha}/N_{\mathrm p}$,
    $\widehat{\beta}_{i,j}\leftarrow S_{\beta}/C_{\beta}$
\ENDFOR

\RETURN
$\{\widehat{\alpha}_{i,j},\widehat{\beta}_{i,j}\}_{j=1}^{D_i}$

\end{algorithmic}
\end{algorithm}

\begin{figure}[t]
    \centering
    \subfloat[ResNet-18 on ImageNet]{
    \includegraphics[width=0.47\columnwidth]{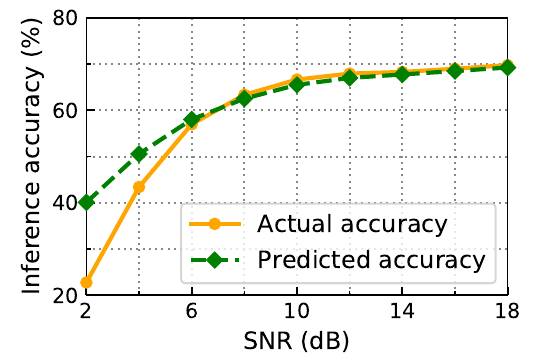}
    \label{fig:resnet18}
    }%
    \hfill
    \subfloat[MobileNet on CIFAR-100]{
    \includegraphics[width=0.47\columnwidth]{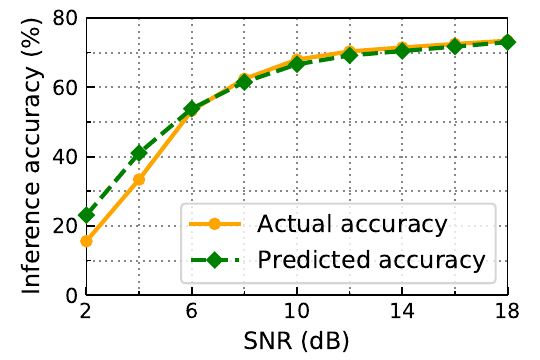}
    \label{fig:mobilenet}
    }%

    \caption{Comparison between the predicted and actual accuracies under different SNR. The prediction matches the actual accuracy well in the high-SNR regime, while a gradually increasing deviation is observed as the SNR decreases.}
    \label{fig:predict_acc}
\end{figure}

Fig.~\ref{fig:predict_acc} compares the predicted and actual accuracies under
different noise levels. The prediction closely matches the actual accuracy in
the high-SNR regime, validating the effectiveness of the proposed metric. As
the noise level increases, the discrepancy becomes more visible because the
higher-order terms neglected in Theorem~\ref{lem:main_metric} are no longer
negligible. Fortunately, considering that effective SNR is often greater than 10 dB in practical wireless systems, our theoretical analysis provides good approximations in most cases~\cite{10dB}. In this SNR range, the prediction error remains below 2\% across both models.

\section{Resource Allocation over AWGN Channels}
\label{sec:sec5}

Building on the accuracy degradation in Section \ref{sec:sec4}, this section develops the resource allocation strategies for both analog and digital transmissions over static AWGN channels in Section \ref{subsec:sec5a} and Section \ref{subsec:sec5b}, respectively. Under such channel conditions, each problem admits an optimal solution.

\subsection{Analog Transmissions}
\label{subsec:sec5a}

Let \(h_i\) and \(\sigma_i^2\) denote the channel gain and noise variance of the \(i\)-th UE, respectively. With retransmission and combining, the effective received SNR of layer \((i,j)\) is deterministic and given by
\begin{equation}
\gamma_{i,j}^{\mathrm{tot}}=\frac{h_i^2 P_{i,j}T_{i,j}(\mathbf{B})}{\sigma_i^2}.
\end{equation}
where $T_{i,j}(\mathbf{B})$ can be expressed through \eqref{eq:T_B_map}. By Proposition~\ref{lemma:analog_mapping}, the corresponding inverse LSNR is
\begin{equation}
\label{eq:awgn_analog_lsnr}
    \frac{1}{LSNR_{i,j}}
    =
    \frac{\sigma_i^2 c_{i,j}N_{i,j}}{h_i^2 P_{i,j}\sum_{k=1}^{i} 2B_{i,j,k}\tau_k}.
\end{equation}

Substituting \eqref{eq:awgn_analog_lsnr} into the weighted accuracy-loss model in $\mathcal{P}1$ yields the following optimization problem:
\begin{align}
    \mathcal{P} 2 : \,
  \min_{\mathbf{B},\mathbf{P}} \,
  & \frac{1}{\sum_{i=1}^m r_i}
  \sum_{i=1}^{m} r_i \sum_{j=1}^{D_i}
  \beta_{i,j}\alpha_{i,j}
  \frac{\sigma_i^2 c_{i,j}N_{i,j}}{h_i^2 P_{i,j}\sum_{k=1}^{i} 2B_{i,j,k}\tau_k}\nonumber\\
  \text{s.t.}\,
  &\eqref{eq:T_min_constraint}\, -\, \eqref{eq:nonneg_BP}\, .\nonumber
\end{align}

The product of $P_{i,j}$ and $B_{i,j,k}$ introduces nonconvexity into the problem. To address this issue, we introduce the auxiliary variable
\begin{equation}
    z_{i,j}= \frac{P_{i,j}}{c_{i,j}N_{i,j}}
    \sum_{k=1}^{i} 2B_{i,j,k}\tau_k,
\end{equation}
which captures the coupled effect of power and bandwidth allocation for layer \((i,j)\). The original problem could be reformulated into an equivalent convex optimization problem. As a result, the closed-form optimal solution can be obtained as follows.

\begin{theorem}[Closed-form for analog schemes under AWGN channels]
\label{the:awgn_analog_closed_form}
For $\mathcal{P}2$, the optimal allocation can be obtained from
\begin{equation}
\label{eq:awgn_analog_z_closed_form}
    \frac{P_{i,j}^{*}}{c_{i,j}N_{i,j}}
    \sum_{k=1}^{i} 2B_{i,j,k}^{*}\tau_k
    =
    \frac{2\bar{P}Bt_m\,a_{i,j}}
    {\sum_{i=1}^{m}\sum_{j=1}^{D_i} a_{i,j} c_{i,j} N_{i,j}}.
\end{equation}
with
\begin{equation}
    a_{i,j}=\sqrt{\frac{r_i\beta_{i,j}\alpha_{i,j}\sigma_i^2}{h_i^2 c_{i,j} N_{i,j}}}.
\end{equation}

Accordingly, the resulting accuracy degradation of the \(i\)-th UE is
\begin{equation}
\label{eq:awgn_delta_acc_i_closed_form}
    \Delta acc_i
    =
    \frac{\sum_{i=1}^{m}\sum_{j=1}^{D_i} a_{i,j} c_{i,j} N_{i,j}}
    {2\bar{P}Bt_mr_i}
    \sum_{j=1}^{D_i} a_{i,j} c_{i,j} N_{i,j},
\end{equation}
and the overall weighted accuracy degradation is
\begin{equation}
\label{eq:awgn_delta_acc_closed_form}
    \Delta acc
    =
    \frac{\left(\sum_{i=1}^{m}\sum_{j=1}^{D_i} a_{i,j}c_{i,j} N_{i,j}\right)^2}
    {2\bar{P}Bt_m\sum_{i=1}^{m} r_i}.
\end{equation}
\end{theorem}
\begin{IEEEproof}
The proof can be found in Appendix~\ref{pro_the2}.
\end{IEEEproof}

Although the bandwidth and power constraints are formulated as inequalities, they are active at the optimum; otherwise, the unused resource can be assigned to any layer with nonzero sensitivity to further reduce the objective, which contradicts optimality. The same argument applies to the
subsequent formulations.

\noindent\textbf{Insights:} Theorem~\ref{the:awgn_analog_closed_form} shows that the product of transmit power
and the equivalent number of transmissions is allocated proportionally to \(a_{i,j}\). Hence, more effective transmission energy is assigned to layers with higher sensitivity, larger parameter
sizes, or poorer channel conditions. Moreover, the weighted accuracy degradation scales as \((\bar{P}Bt_m)^{-1}\), showing the impact of resource and deadline budgets.

\subsection{Digital Transmissions}
\label{subsec:sec5b}

For mobile networks, we often employ discrete quantization and modulation. Specifically, model parameters are first quantized and then modulated using \(M\)-QAM. Under AWGN channels, the bit-error rate (BER) of \(M\)-QAM can be approximated by~\cite{BER}
\begin{equation}
\label{eq:BER_awgn}
    P_{b,i,j}
    \approx
    \frac{4}{\log_2(M_{i,j})}
    \left(1-\frac{1}{\sqrt{M_{i,j}}}\right)
    Q\!\left(
    \sqrt{\frac{3\gamma_{i,j}^{\mathrm{tot}}}{M_{i,j}-1}}
    \right),
\end{equation}
where \(\gamma_{i,j}^{\mathrm{tot}}\) denotes the effective received SNR after retransmission and combining. Then \eqref{eq:BER_awgn} can be rewritten as
\begin{equation}
\label{eq:BER_awgn_compact}
    P_{b,i,j}
    \approx
    K_{i,j}
    Q\!\left(
    \sqrt{
    \eta_{i,j}\frac{h_i^2 P_{i,j}T_{i,j}(\mathbf{B})}{\sigma_i^2}}
    \right),
\end{equation}
where 
\begin{gather}
    K_{i,j}=\frac{4}{\log_2(M_{i,j})}
    \left(1-\frac{1}{\sqrt{M_{i,j}}}\right),\\
    \eta_{i,j}=\frac{3}{M_{i,j}-1}.
\end{gather}

By Proposition~\ref{lemma:digital_mapping}, the inverse LSNR is approximately proportional to the BER. Therefore, the weighted accuracy degradation minimization problem under AWGN channels can be written as
\begin{align}
    \mathcal{P} 3 : \quad
  \min_{\mathbf{B},\mathbf{P}} \quad
  & \frac{1}{\sum_{i=1}^m r_i}
  \sum_{i=1}^{m} r_i \sum_{j=1}^{D_i}
  \beta_{i,j}\alpha_{i,j}\zeta_{i,j}K_{i,j} \nonumber\\
  &\quad \times
  Q\!\left(
  \sqrt{
  \eta_{i,j}\frac{h_i^2 P_{i,j} \sum_k 2B_{i,j,k}\tau_k}{\sigma_i^2 c_{i,j}N_{i,j}}}
  \right)\nonumber\\
  \text{s.t.}\quad
  & \eqref{eq:T_min_constraint}\, -\,
    \eqref{eq:nonneg_BP}\, .\nonumber
\end{align}

Following the same transformation procedure as for $\mathcal{P}2$, the semi-closed-form solution to $\mathcal{P}3$ can be obtained as follows.

\begin{theorem}[Semi-closed-form for digital schemes under AWGN channels]
\label{the:awgn_digital_semiclosed_form}
For the digital AWGN case, the problem admits a semi-closed-form optimal solution. The optimal effective-energy allocation is
\begin{equation}
\label{eq:awgn_digital_z_semiclosed_form}
    \frac{P_{i,j}^{*}}{c_{i,j}N_{i,j}}
    \sum_{k=1}^{i} 2B_{i,j,k}^{*}\tau_k
    =
    \frac{1}{e_{i,j}}
    W\!\left(
    \frac{d_{i,j}^{2}e_{i,j}^{2}}{8\pi(\lambda^*)^{2}}
    \right),
\end{equation}
where $d_{i,j}=\frac{r_i\beta_{i,j}\alpha_{i,j}\zeta_{i,j}K_{i,j}}{c_{i,j} N_{i,j}}$, $e_{i,j}=\frac{\eta_{i,j}h_i^2}{\sigma_i^2}$. \(W(\cdot)\) is the Lambert-\(W\) function, and \(\lambda^*>0\) is the dual variable associated with the average-power constraint. Here, \(\lambda^*\) is a scalar dual variable, which can be efficiently obtained by a simple one-dimensional search.
\end{theorem}
\begin{IEEEproof}
The proof can be found in Appendix~\ref{pro_the3}.
\end{IEEEproof}

\noindent\textbf{Insights:} Theorem~\ref{the:awgn_digital_semiclosed_form} suggests that, compared with the analog solution, the digital allocation is less aggressively amplified by large inter-layer disparities. Mathematically, this is because the Lambert-$W$ function grows slowly for large arguments, so the resource assigned to highly dominant layers increases more moderately. Intuitively, this reflects the ``cliff effect'' of digital transmissions: once a layer receives sufficient resources to achieve a small bit error rate, allocating additional resources yields diminishing returns.

Overall, these AWGN-channel-based solutions illustrate how to allocate resources when channels remain stable. Yet, to apply this framework in dynamic edge AI settings, we also need to adjust these strategies to cope with channel variability, as developed in the next section.

\section{Resource Allocation over Rayleigh Channels}
\label{sec:sec6}
In the previous section, we established the optimal resource allocation strategies under static AWGN channels. By taking channel dynamics into account, this section extends our proposed framework to Rayleigh fading channels. We will develop an optimal solution for analog transmissions in Section \ref{subsec:sec6a} and a heuristic solution for digital transmissions in Section \ref{subsec:sec6b}. 

Different from the static-channel case, the instantaneous channel gain varies during transmission, which leads to random fluctuations in the received SNR. To simplify transmitter control, we adopt a fixed transmit-power strategy and regulate the received quality through a threshold-based stopping rule~\cite{THRESHOLD}. Specifically, for each layer \((i,j)\), a target received SNR threshold \(\Gamma_{i,j}\) is preset at the receiver. Transmission continues until the accumulated received SNR reaches \(\Gamma_{i,j}\), whereupon the receiver stops further retransmissions for that parameter. 

\subsection{Analog Transmissions}
\label{subsec:sec6a}
Under Rayleigh fading and the threshold-based stopping rule, we can derive LSNR below, which serves as an essential step to quantify the accuracy degradation.

\begin{proposition}[Effective layer SNR for analog transmission under Rayleigh channels]
\label{prop:analog_layer_snr_stopping_rule}
For analog transmission, the effective layer SNR under the stopping rule is characterized through the average reciprocal combined SNR. Specifically, the layer SNR satisfies
\begin{equation}
    \label{eq:E_LSNR}
    \frac{1}{LSNR_{i,j}} =
    \frac{1}{\bar{\gamma}_{i,j}}
    e^{\frac{\Gamma_{i,j}}{\bar{\gamma}_{i,j}}}
    E_1\!\left(\frac{\Gamma_{i,j}}{\bar{\gamma}_{i,j}}\right),
\end{equation}
where \(E_1(\cdot)\) denotes the exponential integral function.
\end{proposition}
\begin{IEEEproof}
The detailed proof is deferred to Appendix~\ref{pro_pro3}.
\end{IEEEproof}

Similarly, based on the derived LSNR, accuracy degradation from analog transmissions under Rayleigh fading can be computed through Corollary \ref{cor:main_metric}. To this end, the analog resource-allocation problem over Rayleigh fading channels is formulated as
\begin{align}
  \mathcal{P} 4 : \quad
  \min_{\mathbf{B},\mathbf{P}} \quad
  & \frac{1}{\sum_{i=1}^m r_i}
    \sum_{i=1}^{m}\sum_{j=1}^{D_i}
    r_i\beta_{i,j}\alpha_{i,j}
    \frac{
      \sigma_i^2 G\!\left(T_{i,j}(\mathbf{B})\right)
    }{
      \sigma_{h_i}^2 P_{i,j}T_{i,j}(\mathbf{B})
    } \nonumber\\
  \text{s.t.}\quad
  & \eqref{eq:T_min_constraint}\, -\,
    \eqref{eq:nonneg_BP}\, .\nonumber
\end{align}
where $G(x) = xe^{x-1}E_1\!(x-1)$. To maintain consistency with the optimization variables introduced earlier, $\bar{\gamma}_{i,j}$ and $\Gamma_{i,j}$ are reformulated here as functions of $B_{i,j,k}$ and $P_{i,j}$. Specifically, under the stopping rule, the expected number of transmissions is $T_{i,j} = 1 + \Gamma_{i,j}/\bar{\gamma}_{i,j}$ (determined by the bandwidth allocation in \eqref{eq:T_B_map}), and $\bar{\gamma}_{i,j} = \sigma_{h_i}^2P_{i,j}/\sigma_i^2$, with $\sigma_{h_i}^2$ denoting the channel gain variance.

Following the same variable substitution as in $\mathcal{P}2$ and $\mathcal{P}3$, $\mathcal{P}4$ can be equivalently reformulated as a convex problem, from which a semi-closed-form solution is obtained via the KKT conditions below.

\begin{lemma}[Convexity of the fading penalty]
\label{lem:convex_fading_penalty}
For $G(x)=x e^{x-1}E_1(x-1)$, the function
$\phi(x)=\sqrt{G(x)}$ is strictly convex for $x>1$.
\end{lemma}
\begin{IEEEproof}
See Appendix~\ref{app:proof_convex_fading_penalty}.
\end{IEEEproof}

\begin{theorem}[Semi-closed-form for analog schemes under Rayleigh channels]
\label{the:rayleigh_analog_semiclosed_form_T}
The optimal solution of $\mathcal{P}4$ admits the following semi-closed form:
\begin{equation}
\frac{1}{c_{i,j}N_{i,j}}
\sum_{k=1}^{i}2B_{i,j,k}^{*}\tau_k
=
\psi^{-1}\!\left(\frac{\Lambda_i}{a_{i,j}}\right),
\label{eq:thm_Tstar}
\end{equation}
and
\begin{equation}
\begin{aligned}
&\frac{P_{i,j}^{*}}{c_{i,j}N_{i,j}}
\sum_{k=1}^{i}2B_{i,j,k}^{*}\tau_k \\
&\quad=
\frac{
2\bar P Bt_m a_{i,j}
\sqrt{G\!\left(\psi^{-1}(\Lambda_i/a_{i,j})\right)}}
{\displaystyle
\sum_{u=1}^{m}\sum_{v=1}^{D_u}
a_{u,v}c_{u,v}N_{u,v}
\sqrt{G\!\left(\psi^{-1}(\Lambda_u/a_{u,v})\right)}}.
\end{aligned}
\label{eq:thm_zstar_T}
\end{equation}
Here,
\begin{equation}
a_{i,j}=\sqrt{
\frac{r_i\beta_{i,j}\alpha_{i,j}\sigma_i^2}
{\sigma_{h_i}^2c_{i,j}N_{i,j}}},
\end{equation}
$\phi(T)=\sqrt{G(T)}$,
$\psi(T)=-\phi'(T)=-G'(T)/(2\sqrt{G(T)})$, and
$\Lambda_i=\sum_{k=i}^{m}\mu_k$. The optimal dual variables
$\{\mu_k\}\ge0$ satisfy
\begin{equation}
\mu_k\!\left(
\sum_{i=1}^{k}\sum_{j=1}^{D_i}
c_{i,j}N_{i,j}T_{i,j}^{*}-2Bt_k
\right)=0,
\qquad \forall k.
\label{eq:thm_CS_T}
\end{equation}
Consequently, the overall weighted accuracy degradation is
\begin{equation}
\Delta acc
=
\frac{
\left(
\displaystyle\sum_{i=1}^{m}\sum_{j=1}^{D_i}
a_{i,j}c_{i,j}N_{i,j}
\sqrt{G\!\left(\psi^{-1}(\Lambda_i/a_{i,j})\right)}
\right)^2}
{2\bar P Bt_m\displaystyle\sum_{i=1}^{m}r_i}.
\end{equation}
\end{theorem}

\begin{IEEEproof}
For notational simplicity, we write $T_{i,j}=T_{i,j}(\mathbf B)$ and
introduce the effective-energy variable
\begin{equation}
    z_{i,j}=T_{i,j}P_{i,j}.
\end{equation}
As argued after Theorem~\ref{the:awgn_analog_closed_form}, the
bandwidth and average power constraints are active at the optimum. Let
$C_k=2Bt_k$ and $R=\sum_{i=1}^{m}r_i$. Then $\mathcal{P}4$ can be equivalently
written as
\begin{subequations}
\label{prob:rayleigh_analog_Tz}
\begin{align}
\mathcal{P}4^{\star} : \quad
\min_{\mathbf T,\mathbf z}\quad
&
\frac{1}{R}
\sum_{i=1}^{m}\sum_{j=1}^{D_i}
\frac{
r_i\beta_{i,j}\alpha_{i,j}\sigma_i^2
}{
\sigma_{h_i}^2
}
\frac{G(T_{i,j})}{z_{i,j}}
\label{eq:P4_star_objective}
\\
\mathrm{s.t.}\quad
&
\sum_{i=1}^{k}\sum_{j=1}^{D_i}
c_{i,j}N_{i,j}T_{i,j}
\leq C_k,
\quad k=1,\ldots,m,
\label{eq:common_deadline_constraint}
\\
&
\sum_{i=1}^{m}\sum_{j=1}^{D_i}
c_{i,j}N_{i,j}z_{i,j}
\leq\bar P C_m,
\label{eq:P4_energy_constraint}
\\
&
T_{i,j}>1,\quad z_{i,j}>0,
\quad \forall i,j.
\label{eq:P4_domain_constraint}
\end{align}
\end{subequations}

For fixed $\mathbf T$, the subproblem with respect to $\mathbf z$ is
convex. Define
\begin{equation}
a_{i,j}=\sqrt{
\frac{r_i\beta_{i,j}\alpha_{i,j}\sigma_i^2}
{\sigma_{h_i}^2c_{i,j}N_{i,j}}}.
\end{equation}
Applying the KKT conditions to the effective-energy constraint yields
\begin{equation}
z_{i,j}^{*}
=
\frac{\bar P C_m a_{i,j}\sqrt{G(T_{i,j})}}
{\displaystyle
\sum_{u=1}^{m}\sum_{v=1}^{D_u}
a_{u,v}c_{u,v}N_{u,v}\sqrt{G(T_{u,v})}}.
\label{eq:main_rayleigh_z_given_T}
\end{equation}
Substituting \eqref{eq:main_rayleigh_z_given_T} into the objective of
\eqref{prob:rayleigh_analog_Tz} reduces the optimization over
$\mathbf T$ to
\begin{equation}
\begin{aligned}
\min_{\mathbf T}\quad
&\sum_{i=1}^{m}\sum_{j=1}^{D_i}
a_{i,j}c_{i,j}N_{i,j}\phi(T_{i,j})\\
\mathrm{s.t.}\quad
&\sum_{i=1}^{k}\sum_{j=1}^{D_i}
c_{i,j}N_{i,j}T_{i,j}\le C_k,\quad \forall k.
\end{aligned}
\label{prob:rayleigh_analog_T_reduced}
\end{equation}
By Lemma~\ref{lem:convex_fading_penalty},
\eqref{prob:rayleigh_analog_T_reduced} is convex.

Let $\mu_k\ge0$ be the dual variable associated with the $k$-th
cumulative deadline constraint. Since $T_{i,j}$ appears in all constraints
with $k\ge i$, the KKT stationarity condition is
\begin{equation}
a_{i,j}\phi'(T_{i,j}^{*})+\sum_{k=i}^{m}\mu_k=0.
\end{equation}
Defining
\begin{equation}
\Lambda_i=\sum_{k=i}^{m}\mu_k,
\qquad
\psi(T)=-\phi'(T)=-\frac{G'(T)}{2\sqrt{G(T)}},
\end{equation}
we obtain
\begin{equation}
T_{i,j}^{*}
=\psi^{-1}\!\left(\frac{\Lambda_i}{a_{i,j}}\right),
\end{equation}
which proves \eqref{eq:thm_Tstar}. Substituting this expression into \eqref{eq:main_rayleigh_z_given_T}, together with $C_m=2Bt_m$, gives \eqref{eq:thm_zstar_T}. The multipliers satisfy primal feasibility,
dual feasibility, and the complementary-slackness condition in
\eqref{eq:thm_CS_T}.

Finally, substituting \eqref{eq:main_rayleigh_z_given_T} into the original weighted accuracy degradation gives
\begin{equation}
\Delta acc
=
\frac{
\left(
\displaystyle\sum_{i=1}^{m}\sum_{j=1}^{D_i}
a_{i,j}c_{i,j}N_{i,j}\sqrt{G(T_{i,j}^{*})}
\right)^2}
{2\bar P Bt_m\displaystyle\sum_{i=1}^{m}r_i},
\end{equation}
which completes the proof.
\end{IEEEproof}

\noindent\textbf{Insights:}
For analog schemes, the Rayleigh fading channel modifies the effective layer importance from \(a_{i,j}\) to \(a_{i,j}\sqrt{G(\psi^{-1}\!\left(
\Lambda_i/ a_{i,j} \right))}\), where \(G(T)\) quantifies the penalty induced by channel fluctuations. Therefore, unlike the AWGN case, the optimal allocation in Rayleigh fading must account for both task importance and fading uncertainty. Importantly, \(G(T)\) approaches 1 as transmissions or bandwidth increase, indicating that retransmissions gradually average out the fading randomness. As a result, the Rayleigh solution asymptotically converges to the AWGN allocation rule.

\subsection{Digital Transmissions}
\label{subsec:sec6b}

Similar to the analog case, our initial step for digital transmission is to characterize the accuracy degradation by evaluating LSNR. By Corollary \ref{cor:main_metric}, LSNR is linked to the expected bit error rate (BER) under the threshold-based stopping rule, as given below.

\begin{proposition}
[Expected BER for Digital Transmission under Rayleigh Channels]
\label{prop:digital_layer_snr_stopping_rule}
For digital transmission under Rayleigh channels, the expected BER is
\begin{equation}
\label{eq:lsnr_rayleigh_digital}
\begin{aligned}
P_{b,i,j}
={}&
K_{i,j}
Q\!\left(
\sqrt{\eta_{i,j}\Gamma_{i,j}}
\right) \\
&-
K_{i,j}
\sqrt{
\frac{
\eta_{i,j}\bar{\gamma}_{i,j}
}{
\eta_{i,j}\bar{\gamma}_{i,j}+2
}
}
e^{\frac{\Gamma_{i,j}}{\bar{\gamma}_{i,j}}} \\
&\quad {}\times
Q\!\left(
\sqrt{
\frac{
\left(\eta_{i,j}\bar{\gamma}_{i,j}+2\right)
\Gamma_{i,j}
}{
\bar{\gamma}_{i,j}
}
}
\right).
\end{aligned}
\end{equation}
\end{proposition}
\begin{IEEEproof}
The corresponding derivation is provided in Appendix~\ref{pro_pro4}.
\end{IEEEproof}

By substituting the expected BER expression into our general weighted accuracy-loss framework, the digital resource allocation problem over Rayleigh fading channels is expressed as
\begin{align}
  \mathcal{P} 5 : \quad
  \min_{\mathbf{B},\mathbf{P}} \quad
  & \frac{1}{\sum_{i=1}^m r_i}
  \sum_{i=1}^{m} r_i
  \sum_{j=1}^{D_i}
  \beta_{i,j}\alpha_{i,j}\zeta_{i,j} P_{b,i,j} \nonumber\\
  \text{s.t.} \quad
  &\eqref{eq:T_min_constraint}\, -\, \eqref{eq:nonneg_BP}\, .\nonumber
\end{align}

As in the analog case, we use the equivalent transmission variables $\mathbf T$ to represent the bandwidth allocation block. Since the objective and average power constraint depend on $\mathbf B$ only through $\mathbf T(\mathbf B)$, and any $\mathbf T$ satisfying \eqref{eq:common_deadline_constraint} admits a feasible interval-wise bandwidth allocation, $\mathcal{P}5$ can be equivalently reformulated as
\begin{subequations}
\label{prob:P5_star}
\begin{align}
\mathcal{P} 5 ^{\star} : \quad
\min_{\mathbf T,\mathbf P}\quad
&
F(\mathbf T,\mathbf P)
\label{eq:P5_star_objective}
\\
\mathrm{s.t.}\quad
&
\eqref{eq:common_deadline_constraint},
\nonumber\\
&
\sum_{i=1}^{m}\sum_{j=1}^{D_i}
c_{i,j}N_{i,j}T_{i,j}
\left(P_{i,j}-\bar P\right)
\leq0,
\label{eq:P5_star_power}
\\
&
T_{i,j}\geq1,\quad P_{i,j}\geq0,
\quad \forall i,j.
\label{eq:P5_star_domain}
\end{align}
\end{subequations}
where
\begin{equation}
F(\mathbf T,\mathbf P)
=
\frac{1}{\sum_{i=1}^{m}r_i}
\sum_{i=1}^{m}\sum_{j=1}^{D_i}
r_i\alpha_{i,j}\beta_{i,j}\zeta_{i,j}
P_{b,i,j}(T_{i,j},P_{i,j}).
\label{eq:P5_objective_function}
\end{equation}

Problem $\mathcal{P}5^{\star}$ remains non-convex because $\mathbf T$ and $\mathbf P$ are coupled in both the expected BER and the average-power constraint. To obtain an efficient and feasible solution, we develop an iterative algorithm based on alternating optimization (AO) and successive convex approximation (SCA). In particular, we alternately optimize $\mathbf T$ and $\mathbf P$ while keeping the other variables fixed. This leads to a sequence of tractable surrogate subproblems that can be solved efficiently.

Let $\mathcal X_T(\mathbf P)$ and $\mathcal X_P(\mathbf T)$ denote the feasible sets of
$\mathbf T$ and $\mathbf P$, respectively, obtained from \eqref{prob:P5_star} after fixing the other block.

Consider a generic variable block $\mathbf x\in\{\mathbf T,\mathbf P\}$, with the other block fixed. At the $s$-th SCA iteration, we construct the proximal first-order surrogate
\begin{equation}
\begin{aligned}
\widetilde f_x(\mathbf x;\mathbf x^{(s)})
={}&
f_x(\mathbf x^{(s)})
+
\nabla f_x(\mathbf x^{(s)})^{T}
(\mathbf x-\mathbf x^{(s)})
\\
&+
\frac{\kappa_x^{(s)}}{2}
\|\mathbf x-\mathbf x^{(s)}\|_2^2,
\end{aligned}
\label{eq:proximal_surrogate}
\end{equation}
where $f_x$ denotes $F(\mathbf T,\mathbf P)$ with the other variable block fixed, and $\kappa_x^{(s)}>0$ is adaptively selected via backtracking to ensure that the surrogate majorizes the original objective. 

The next SCA iterate is obtained by solving
\begin{equation}
\mathbf x^{(s+1)}
=
\arg\min_{\mathbf x\in\mathcal X_x}
\widetilde f_x(\mathbf x;\mathbf x^{(s)}).
\label{eq:sca_update}
\end{equation}
Since $\kappa_x^{(s)}>0$, the surrogate is strongly convex. Moreover, the constraints of each subproblem are linear. Therefore, \eqref{eq:sca_update} is a convex quadratic program. After the inner SCA iterations for one block converge, the updated block is fixed and the other block is optimized in the same manner. Repeating this procedure yields a suboptimal solution to $\mathcal{P}5^{\star}$.

\begin{algorithm}[t]
\caption{AO--SCA Algorithm for $\mathcal{P}5$}
\label{alg:ao_sca}
\begin{algorithmic}[1]

\REQUIRE Feasible $\{\mathbf T^{(0)},\mathbf P^{(0)}\}$,
$I_{\max}$, $S_{\max}$, $\epsilon_{\mathrm{out}}$,
$\epsilon_{\mathrm{in}}$, and $\varepsilon_0>0$

\ENSURE Feasible allocation
$\{\mathbf B^\star,\mathbf P^\star\}$

\STATE $F^{(0)}\leftarrow
F(\mathbf T^{(0)},\mathbf P^{(0)})$

\FOR{$n=0,\ldots,I_{\max}-1$}

    \STATE $\mathbf T^{(n,0)}\leftarrow\mathbf T^{(n)}$

    \FOR{$s=0,\ldots,S_{\max}-1$}

        \STATE Select $\kappa_T^{(n,s)}$ via backtracking

        \STATE
    $\displaystyle
    \mathbf T^{(n,s+1)}
    \leftarrow
    \arg\min_{\mathbf T\in\mathcal X_T(\mathbf P^{(n)})}
    \widetilde f_T
    \left(\mathbf T;\mathbf T^{(n,s)}\right)$

        \IF{$\displaystyle
        \frac{
        \|\mathbf T^{(n,s+1)}-\mathbf T^{(n,s)}\|_2
        }{
        \|\mathbf T^{(n,s)}\|_2+\varepsilon_0
        }
        \leq\epsilon_{\mathrm{in}}$}
            \STATE \textbf{break}
        \ENDIF

    \ENDFOR

    \STATE
    $\mathbf T^{(n+1)}\leftarrow\mathbf T^{(n,s+1)}$,
    $\mathbf P^{(n,0)}\leftarrow\mathbf P^{(n)}$

    \FOR{$s=0,\ldots,S_{\max}-1$}

        \STATE Select $\kappa_P^{(n,s)}$ via backtracking

        \STATE
    $\displaystyle
    \mathbf P^{(n,s+1)}
    \leftarrow
    \arg\min_{\mathbf P\in\mathcal X_P(\mathbf T^{(n+1)})}
    \widetilde f_P
    \left(\mathbf P;\mathbf P^{(n,s)}\right)$

        \IF{$\displaystyle
        \frac{
        \|\mathbf P^{(n,s+1)}-\mathbf P^{(n,s)}\|_2
        }{
        \|\mathbf P^{(n,s)}\|_2+\varepsilon_0
        }
        \leq\epsilon_{\mathrm{in}}$}
            \STATE \textbf{break}
        \ENDIF

    \ENDFOR

    \STATE
    $\mathbf P^{(n+1)}\leftarrow\mathbf P^{(n,s+1)}$

    \STATE
    $F^{(n+1)}
    \leftarrow
    F(\mathbf T^{(n+1)},\mathbf P^{(n+1)})$

    \IF{$\displaystyle
    \frac{
    |F^{(n+1)}-F^{(n)}|
    }{
    |F^{(n)}|+\varepsilon_0
    }
    \leq\epsilon_{\mathrm{out}}$}
        \STATE \textbf{break}
    \ENDIF

\ENDFOR

\STATE
$\mathbf T^\star\leftarrow\mathbf T^{(n+1)}$,
$\mathbf P^\star\leftarrow\mathbf P^{(n+1)}$

\STATE Recover a feasible $\mathbf B^\star$ satisfying
$\mathbf T(\mathbf B^\star)=\mathbf T^\star$

\RETURN $\{\mathbf B^\star,\mathbf P^\star\}$

\end{algorithmic}
\end{algorithm}

\section{Performance Evaluation}
\label{sec:sec7}
In this section, we conduct performance evaluation to demonstrate the effectiveness of our proposed layer-importance-aware model transmission schemes.

\subsection{Experimental Settings}

We consider a multi-user AI model downloading system where a BS delivers parameters to multiple UEs over a shared wireless channel. Unless otherwise specified, the total available BS bandwidth is $200$\,MHz, supporting an effective spatial multiplexing gain of four to serve UEs in parallel. The default system contains 7 UEs randomly distributed within a $1$\,km$^2$ area, with equal importance weights assigned to all users. To examine different resource regimes, we vary one system parameter while fixing the others. Specifically, we study the effects of latency under average power budget $\bar{P}=30$\,dBm, the effects of power under latency requirement $t_m=4$\,s, the effects of bandwidth under $t_m=0.8$\,s and $\bar{P}=30$\,dBm, and the effects of the number of users under $t_m=4$\,s and $\bar{P}=24$\,dBm.

\noindent\textbf{Models and Datasets.}
We consider four representative DNN architectures, namely MobileNet, ShuffleNet, ResNet-18, and VGG-16, which cover both lightweight and relatively large models. These models are assigned to different UEs and evaluated on CIFAR-10, CIFAR-100, and the ImageNet-1K validation set, thereby creating heterogeneous user tasks in terms of model scale, layer structure, and inference difficulty. The reported average accuracy is averaged across all UEs. The detailed model--dataset assignments, model sizes, and error-free inference accuracies are summarized in
Table~\ref{tab:experimental_tasks}.

\begin{table}[!t]
\caption{Model--dataset pairs used in the experiments}
\centering
\label{tab:experimental_tasks}
\begin{tabular}{|c|c|c|c|c|}
\hline
UE & Model & Dataset & Params (M) & Acc. (\%)\\
\hline
1 & ResNet-18    & CIFAR-10  & 11.16  & 93.00 \\
2 & ResNet-18    & CIFAR-100 & 11.21  & 68.37 \\
3 & ResNet-18    & ImageNet  & 11.68  & 70.02 \\
4 & VGG-16       & ImageNet  & 138.34 & 71.25 \\
5 & ShuffleNetV2 & CIFAR-100 & 0.44   & 67.81 \\
6 & MobileNetV2  & CIFAR-10  & 2.22   & 94.05 \\
7 & MobileNetV2  & CIFAR-100 & 2.33   & 74.31 \\
\hline
\end{tabular}
\end{table}

\noindent\textbf{Transmission Setup.}
For analog transmission, model parameters are directly conveyed by linearly modulated waveforms over the wireless channel.  For digital transmission except for the error-free transmission baseline, all model parameters in the digital schemes are uniformly quantized to $6$ bits prior to modulation, so as to keep the transmission load practically meaningful under latency constraints. This is because a higher bit-level will significantly increase the transmission delay of digital transmissions with minimal accuracy gain in our settings. Unless otherwise specified, $4$-QAM is used for digital transmission, while higher-order modulation is adopted only under stringent latency requirements to reduce the symbol overhead. Both analog and digital schemes are evaluated under the same bandwidth, latency, and average power constraints.

\noindent\textbf{Baselines.} We compare our proposed design against three baselines: (1) \textit{Model-wise importance-aware allocation}, which allocates resources based on model-level importance but treats all layers within a model equally, highlighting the value of fine-grained layer-wise scheduling; (2) \textit{MSE-oriented allocation}, a conventional communication baseline minimizing mean-squared reconstruction error rather than maximizing final inference accuracy; and (3) \textit{Error-free transmission}, a digital benchmark that quantizes model parameters to fit the maximum error-free rate under given resource constraints. Specifically, we use finite blocklength theory \cite{FBR} under a target packet error rate of $10^{-9}$ to compute the maximum error-free rate, which approximates an error-free transmission setting.

\begin{figure}[t!]
    \centering
    \includegraphics[width=0.8\linewidth]{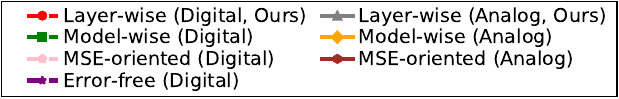}
    
    \vspace{0.3em}

    \subfloat[Accuracy vs. latency budget.]{
    \includegraphics[width=0.47\columnwidth]{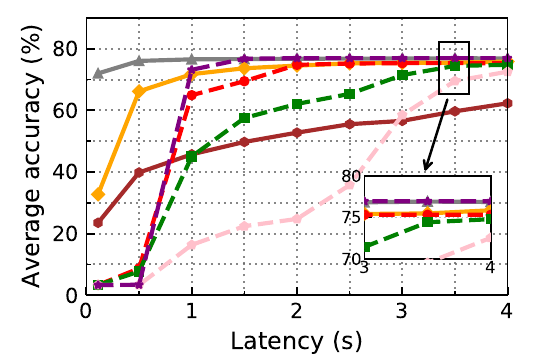}
    \label{fig:subA}
    }%
    \hfill
    \subfloat[Accuracy vs. power budget.]{
    \includegraphics[width=0.47\columnwidth]{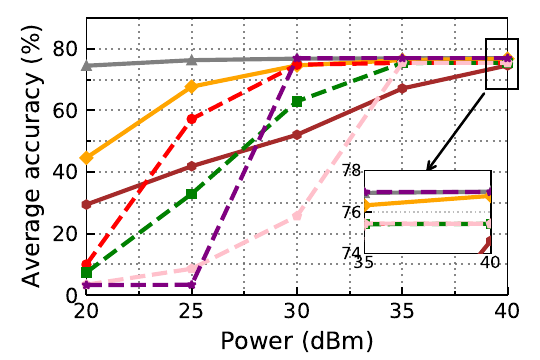}
    \label{fig:subB}
    }%
    
    \par\vspace{0.3em}
    
    \subfloat[Accuracy vs. total bandwidth.]{
    \includegraphics[width=0.47\columnwidth]{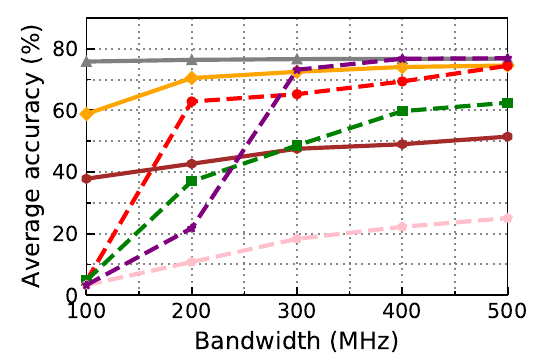}
    \label{fig:subC}
    }%
    \hfill
    \subfloat[Accuracy vs. number of users.]{
    \includegraphics[width=0.47\columnwidth]{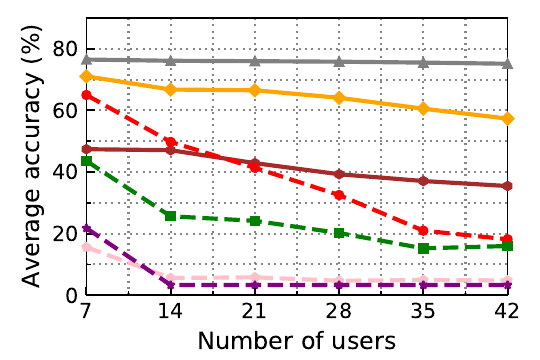}
    \label{fig:subD}
    }%

    \caption{Performance under AWGN channels.}
    \label{fig:main}
\end{figure}

\subsection{Performance under AWGN and Rayleigh Channels}
\begin{figure}[t!]
    \centering
    \includegraphics[width=0.8\linewidth]{legend_only.pdf}
    
    \vspace{0.3em}

    \subfloat[Accuracy vs. latency budget.]{
    \includegraphics[width=0.47\columnwidth]{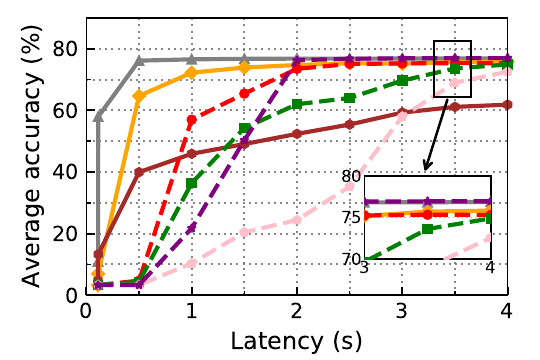}
    \label{fig:subA2}
    }%
    \hfill
    \subfloat[Accuracy vs. power budget.]{
    \includegraphics[width=0.47\columnwidth]{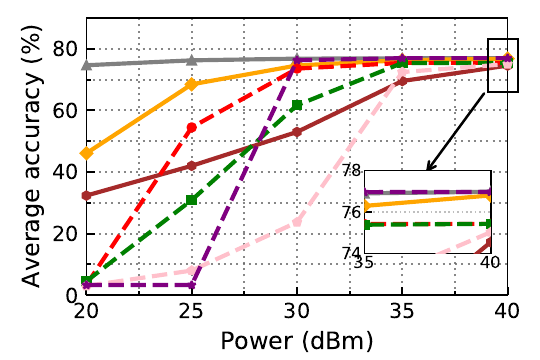}
    \label{fig:subB2}
    }%
    
    \par\vspace{0.3em}
    
    \subfloat[Accuracy vs. total bandwidth.]{
    \includegraphics[width=0.47\columnwidth]{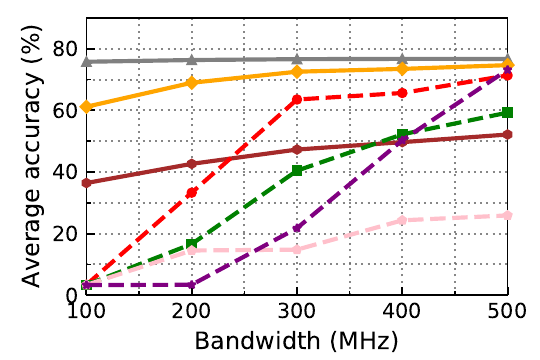}
    \label{fig:subC2}
    }%
    \hfill
    \subfloat[Accuracy vs. number of users.]{
    \includegraphics[width=0.47\columnwidth]{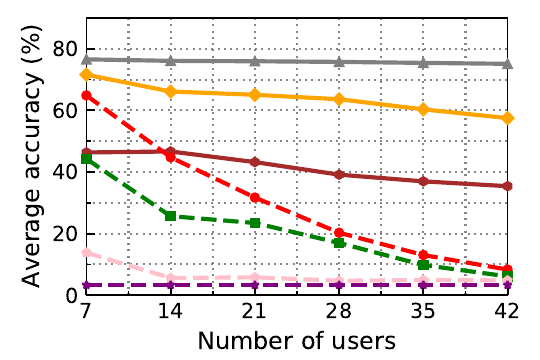}
    \label{fig:subD2}
    }%
    
    \caption{Performance under Rayleigh channels.}
    \label{fig:main2}
\end{figure}

Results under AWGN and Rayleigh fading channels are presented in Fig.~\ref{fig:main} and Fig.~\ref{fig:main2}, respectively. 

\noindent\textbf{Overall Superiority.} The proposed layer-importance-aware schemes consistently outperform all baselines across both channel models, which highlights the critical necessity of exploiting fine-grained layer-wise heterogeneity. The \textit{model-wise} baseline, which accounts for macro-level task differences, falls short because it sub-optimally treats all layers within a model equally, thereby wasting valuable resources on less critical parameters. Furthermore, the \textit{MSE-oriented} baseline underperforms because merely minimizing signal reconstruction distortion fails to capture the unequal contributions of different layers to the final inference accuracy. The \textit{error-free} digital benchmark exhibits poor performance, particularly under tight resource constraints. To strictly satisfy the finite blocklength capacity limits without transmission errors, this baseline is forced to quantize model parameters to extremely low bit-widths. 

\noindent\textbf{Analog vs. Digital Transmission Paradigms.} Analog transmission generally outperforms digital transmission under the same resource budgets, especially in the resource-limited regime. According to Proposition~\ref{lemma:digital_mapping}, the LSNR in digital transmission is closely related to the BER. When the received SNR decreases, the BER increases rapidly, which leads to more severe model reconstruction errors and hence larger accuracy degradation. In contrast, analog transmission exhibits a more graceful performance degradation as the channel quality deteriorates.

\noindent\textbf{Latency and Power Efficiency.} The proposed analog scheme significantly minimizes the resource overhead required to reach target accuracies. Specifically, Fig.~\ref{fig:subA} and Fig.~\ref{fig:subB} illustrate the latency and power trade-offs under AWGN, while their counterparts under Rayleigh fading are depicted in Fig.~\ref{fig:subA2} and Fig.~\ref{fig:subB2}, respectively. Under AWGN with stringent latency constraints, our approach yields a $39.3$-percentage-point accuracy gain over the second-best method. Even under the amplified latency sensitivity of Rayleigh fading, the proposed analog scheme successfully maintains strong inference performance while cutting the required latency by $75\%$. Furthermore, as shown in the low-power regimes of Fig.~\ref{fig:subB} and Fig.~\ref{fig:subB2}, the proposed method secures a $>30$-percentage-point advantage, equivalent to saving approximately $10$\,dB in power budgets compared to competing schemes.

\noindent\textbf{Bandwidth Efficiency and Scalability.} The advantages of our scheme extend to bandwidth utilization and multi-user scalability, as detailed in Fig.~\ref{fig:subC} and Fig.~\ref{fig:subD} for AWGN channels, and Fig.~\ref{fig:subC2} and Fig.~\ref{fig:subD2} for Rayleigh channels. The proposed analog scheme reduces the requisite bandwidth by up to $200$\,MHz to achieve target accuracies. Notably, as the number of users increases and resource contention intensifies, the performance trends in Fig.~\ref{fig:subD} and Fig.~\ref{fig:subD2} demonstrate that our scheme degrades much more gracefully than baselines, establishing its superior robustness in dense multi-user environments.

\noindent\textbf{Impact of Channel Fading.} While similar trends are observed under AWGN and Rayleigh channels, Rayleigh fading causes much more pronounced degradation in resource-limited regimes. This is because deep fading severely limits transmission reliability under tight deadlines, making the performance highly sensitive to latency. 
For example, near the minimum feasible latency, a further $1\%$ reduction in the latency causes an accuracy drop of over $30$\%. Conversely, this also highlights the effectiveness of retransmission: even a marginal latency allowance can substantially reduce deep-fading loss. Overall, the proposed analog approach remains robust, reducing the required latency by $75\%$ even under severe fading. Finally, as available resources (latency, power, or bandwidth) increase, fading-induced degradation is gradually mitigated, and the Rayleigh performance approaches the AWGN upper bound.

\subsection{Robustness to Imperfect CSI}
While perfect CSI is assumed above, practical systems inevitably suffer from channel uncertainty. We evaluate robustness to imperfect CSI using a generic Gauss--Markov formulation \cite{IMPERFECTCSI}:
\begin{equation}
    \label{eq:csi}
    \hat{h} = \rho h + \sqrt{1 - \rho^2}\,\epsilon
\end{equation}
where $\rho \in [0,1]$ denotes the CSI quality (with $\rho=1$ being perfect CSI) and $\epsilon \sim \mathcal{CN}(0,1)$. 

\begin{figure}[t]
    \centering
    \subfloat[Analog / AWGN]{
    \includegraphics[width=0.47\columnwidth]{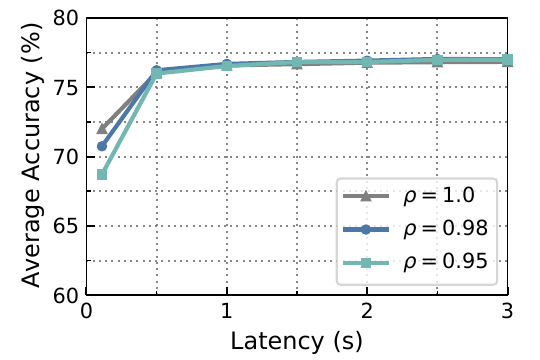}
    \label{fig:awgn_analog}
    }%
    \hfill
    \subfloat[Digital / AWGN]{
    \includegraphics[width=0.47\columnwidth]{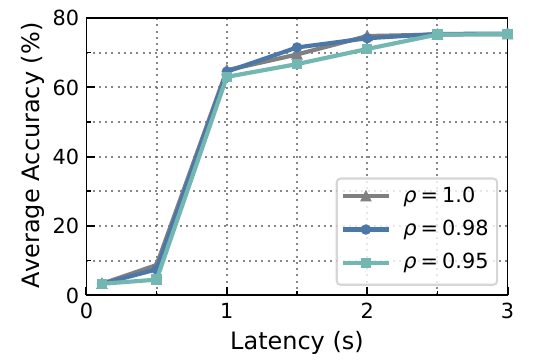}
    \label{fig:awgn_digital}
    }%

    \vspace{0.5em}
    
    \subfloat[Analog / Rayleigh]{
    \includegraphics[width=0.47\columnwidth]{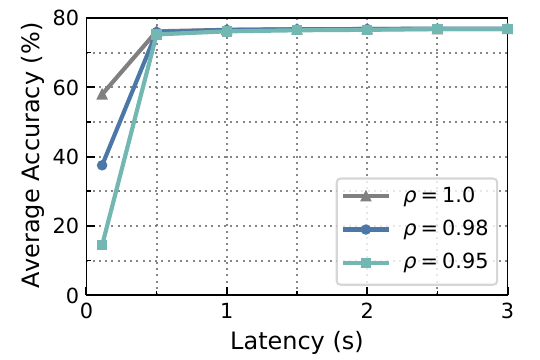}
    \label{fig:rayleigh_analog}
    }%
    \hfill
    \subfloat[Digital / Rayleigh]{
    \includegraphics[width=0.47\columnwidth]{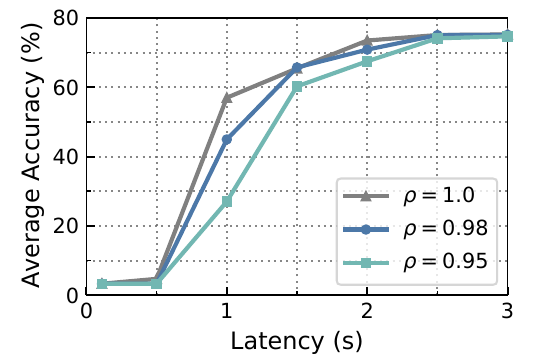}
    \label{fig:rayleigh_digital}
    }%

    \caption{Impact of CSI under varied latency budgets.}
    \label{fig:csi}
\end{figure}

As shown in Fig.~\ref{fig:csi}, our proposed schemes are highly resilient to mild CSI mismatch. When $\rho \geq 0.98$, the performance curves virtually overlap with the perfect CSI baseline, demonstrating negligible accuracy drops across both analog and digital schemes in AWGN environments. The adverse impact of severe CSI imperfection ($\rho=0.95$) is localized entirely to highly constrained regimes (e.g., extremely low latency under Rayleigh fading), where the compounded effects of deep fading and estimation errors deteriorate the received signal quality. Nonetheless, this minor performance gap vanishes rapidly as latency or power budgets are relaxed, confirming that the proposed layer-importance-aware designs remain highly robust under realistic channel conditions.

\section{Conclusion}
\label{sec:sec8}
In this paper, we proposed a layer-importance-aware model transmission framework for multi-user AI model downloading. By analyzing the impact of channel noise on inference accuracy, we established accuracy metrics to characterize the contribution of different model layers. Based on this, the multi-user model transmission problem was formulated as an accuracy degradation minimization problem under latency and average power constraints. For AWGN channels, optimal resource allocation solutions were derived for both analog and digital schemes. For Rayleigh channels, we developed an optimal solution for the analog scheme and an efficient AO-SCA-based algorithm for the digital scheme. The results showed that the proposed schemes can significantly improve the inference accuracy under the same communication budget. In particular, the analog layer-wise design demonstrated clear advantages in resource-constrained regimes and strong robustness under fading channels and imperfect CSI. These results confirm the effectiveness of layer-importance-aware transmission for resource-efficient wireless model delivery.

This paper opens several important directions for future work. First, our analysis relies on a small-perturbation assumption; extending the analytical framework to the high-noise regime, where higher-order terms become non-negligible, would broaden its applicability. Second, extending the framework to multi-cell scenarios, as well as to emerging on-device foundation models, would be valuable for next-generation edge intelligence.

{\appendices
\section{Proof of Proposition \ref{lemma:digital_mapping}}
\label{pro_pro2}

For layer $(i,j)$, the LSNR definition gives
\begin{equation}
\label{eq:digital_proof_start}
\frac{1}{LSNR_{i,j}}
=
\frac{
\mathbb E\!\left[\|\Delta\mathbf w_{i,j}\|^2\right]
}{
\mathbb E\!\left[\|\mathbf w_{i,j}\|^2\right]
}.
\end{equation}
Let $s_k\in\{0,1\}$ denote the error indicator of the $k$-th
bit, where $s_k=1$ indicates a bit flip. The reconstruction error
of a parameter is
\begin{equation}
\label{eq:digital_reconstruction_error_mapping}
e_w=\hat w-w
=
\Delta\sum_{k=0}^{b-1}s_k(1-2n_k)2^k.
\end{equation}

Applying \eqref{eq:digital_reconstruction_error_mapping} to all
parameters in layer $(i,j)$ yields
\begin{equation}
\begin{aligned}
\mathbb E\!\left[\|\Delta\mathbf w_{i,j}\|^2\right]
=
\Delta^2
\mathbb E\!\left[
\sum_{\ell=1}^{N_{i,j}}
\left(
\sum_{k=0}^{b-1}
s_{\ell,k}(1-2n_{\ell,k})2^k
\right)^2
\right],
\end{aligned}
\label{eq:digital_expand_full}
\end{equation}
where $n_{\ell,k}$ and $s_{\ell,k}$ denote the original bit and
the error indicator of the $k$-th bit of the $\ell$-th parameter,
respectively.

Expanding the square gives
\begin{equation}
\begin{aligned}
&
\left(
\sum_{k=0}^{b-1}
s_{\ell,k}(1-2n_{\ell,k})2^k
\right)^2
\\
&=
\sum_{k=0}^{b-1}
s_{\ell,k}^2(1-2n_{\ell,k})^2 4^k
\\
&\quad+
\sum_{k\neq t}
s_{\ell,k}s_{\ell,t}
(1-2n_{\ell,k})(1-2n_{\ell,t})2^{k+t}.
\end{aligned}
\label{eq:digital_expand_square}
\end{equation}
Since $s_{\ell,k},n_{\ell,k}\in\{0,1\}$, we have
$s_{\ell,k}^2=s_{\ell,k}$ and
$(1-2n_{\ell,k})^2=1$. Under independent and identically
distributed bit flips with probability $P_{b,i,j}$, the expected
diagonal term is therefore
\begin{equation}
\label{eq:digital_first_term_expectation}
\mathbb E\!\left[
\sum_{k=0}^{b-1}s_{\ell,k}4^k
\right]
=
P_{b,i,j}\sum_{k=0}^{b-1}4^k.
\end{equation}

For $k\neq t$, independence gives
$\mathbb E[s_{\ell,k}s_{\ell,t}]=P_{b,i,j}^2$.
Hence, the cross terms are of order
$O(P_{b,i,j}^2)$ and are negligible relative to the diagonal
term when $P_{b,i,j}\ll1$. It follows that
\begin{equation}
\label{eq:digital_numerator_approx}
\mathbb E\!\left[\|\Delta\mathbf w_{i,j}\|^2\right]
\approx
N_{i,j}\Delta^2P_{b,i,j}
\sum_{k=0}^{b-1}4^k.
\end{equation}

Substituting \eqref{eq:digital_numerator_approx} into
\eqref{eq:digital_proof_start} gives
\begin{equation}
\begin{aligned}
\frac{1}{LSNR_{i,j}}
&\approx
\frac{
N_{i,j}\Delta^2P_{b,i,j}
\sum_{k=0}^{b-1}4^k
}{
\mathbb E\!\left[\|\mathbf w_{i,j}\|^2\right]
}
\\
&=
\underbrace{
\frac{
N_{i,j}\Delta^2
\sum_{k=0}^{b-1}4^k
}{
\mathbb E\!\left[\|\mathbf w_{i,j}\|^2\right]
}
}_{\zeta_{i,j}}
P_{b,i,j},
\end{aligned}
\end{equation}
which proves \eqref{eq:digital_mapping_linear}.

\section{Proof of Theorem \ref{the:awgn_analog_closed_form}}
\label{pro_the2}

Introducing
$z_{i,j}=T_{i,j}(\mathbf B)P_{i,j}$ and writing
$T_{i,j}$ for $T_{i,j}(\mathbf B)$ for brevity, the analog
transmission problem can be equivalently rewritten as
\begin{equation}
\min_{\mathbf z}\quad
\frac{1}{\sum_{i=1}^m r_i}
\sum_{i=1}^{m}\sum_{j=1}^{D_i}
\frac{r_i\beta_{i,j}\alpha_{i,j}\sigma_i^2}
{h_i^2 z_{i,j}}
\label{eq:app_awgn_analog_obj}
\end{equation}
subject to
\begin{equation}
\sum_{i=1}^{m}\sum_{j=1}^{D_i}
c_{i,j}N_{i,j}z_{i,j}
\leq \bar P C_m,
\qquad
z_{i,j}>0,\ \forall i,j,
\label{eq:app_awgn_analog_constraint}
\end{equation}
where $C_m=2Bt_m$ is the total symbol budget. Since the
objective and power constraint depend on the original variables
only through $\mathbf z$, the bandwidth-related constraints in
\eqref{eq:B_slot_constraint} and \eqref{eq:T_min_constraint}
can be handled separately after obtaining $\mathbf z^{*}$.

Since $1/z_{i,j}$ is convex over $z_{i,j}>0$, the resulting
problem is convex. Moreover, the objective is decreasing in
each $z_{i,j}$; hence, the power constraint must be active at
the optimum:
\begin{equation}
\sum_{i=1}^{m}\sum_{j=1}^{D_i}
c_{i,j}N_{i,j}z_{i,j}
=
\bar P C_m.
\label{eq:app_awgn_analog_active}
\end{equation}

Define
\begin{equation}
a_{i,j}
=
\sqrt{
\frac{r_i\beta_{i,j}\alpha_{i,j}\sigma_i^2}
{h_i^2 c_{i,j}N_{i,j}}
},
\end{equation}
and, for notational brevity, let
\begin{equation}
R=\sum_{i=1}^{m}r_i,
\qquad
S=\sum_{i=1}^{m}\sum_{j=1}^{D_i}
c_{i,j}N_{i,j}a_{i,j}.
\end{equation}
The Lagrangian is
\begin{equation}
\begin{aligned}
\mathcal L(\mathbf z,\lambda)
={}&
\frac{1}{R}
\sum_{i=1}^{m}\sum_{j=1}^{D_i}
\frac{a_{i,j}^{2}c_{i,j}N_{i,j}}{z_{i,j}}
\\
&+
\lambda\left(
\sum_{i=1}^{m}\sum_{j=1}^{D_i}
c_{i,j}N_{i,j}z_{i,j}
-\bar P C_m
\right).
\end{aligned}
\end{equation}
The stationarity condition gives
\begin{equation}
z_{i,j}
=
\frac{a_{i,j}}{\sqrt{\lambda R}}.
\label{eq:app_awgn_analog_z_temp}
\end{equation}
Substituting \eqref{eq:app_awgn_analog_z_temp} into
\eqref{eq:app_awgn_analog_active} yields
\begin{equation}
\frac{1}{\sqrt{\lambda R}}
=
\frac{\bar P C_m}{S}.
\end{equation}
Therefore,
\begin{equation}
z_{i,j}^{*}
=
\frac{\bar P C_m\,a_{i,j}}{S}
=
\frac{\bar P C_m\,a_{i,j}}
{\sum_{u=1}^{m}\sum_{v=1}^{D_u}
c_{u,v}N_{u,v}a_{u,v}},
\end{equation}
which proves \eqref{eq:awgn_analog_z_closed_form} because
$C_m=2Bt_m$.

Using
\begin{equation}
\frac{\beta_{i,j}\alpha_{i,j}\sigma_i^2}
{h_i^2a_{i,j}}
=
\frac{c_{i,j}N_{i,j}a_{i,j}}{r_i},
\end{equation}
the accuracy degradation of UE $i$ becomes
\begin{equation}
\begin{aligned}
\Delta acc_i
&=
\sum_{j=1}^{D_i}
\frac{\beta_{i,j}\alpha_{i,j}\sigma_i^2}
{h_i^2z_{i,j}^{*}}
\\
&=
\frac{S}{\bar P C_m r_i}
\sum_{j=1}^{D_i}
c_{i,j}N_{i,j}a_{i,j},
\end{aligned}
\end{equation}
which, together with $C_m=2Bt_m$, proves
\eqref{eq:awgn_delta_acc_i_closed_form}.

Finally, the overall weighted accuracy degradation is
\begin{equation}
\begin{aligned}
\Delta acc
&=
\frac{1}{R}
\sum_{i=1}^{m}r_i\Delta acc_i
\\
&=
\frac{S^2}{\bar P C_m R}
\\
&=
\frac{
\left(
\sum_{i=1}^{m}\sum_{j=1}^{D_i}
c_{i,j}N_{i,j}a_{i,j}
\right)^2
}{
\bar P C_m\sum_{i=1}^{m}r_i
}.
\end{aligned}
\end{equation}
Substituting $C_m=2Bt_m$ proves
\eqref{eq:awgn_delta_acc_closed_form} and completes the proof.

\section{Proof of Theorem
\ref{the:awgn_digital_semiclosed_form}}
\label{pro_the3}

Following the same effective-energy transformation as in the proof of Theorem~\ref{the:awgn_analog_closed_form}, define $z_{i,j}=T_{i,j}P_{i,j}$ and $R=\sum_{i=1}^{m}r_i$. Problem $\mathcal{P}3$ can then be equivalently
rewritten as
\begin{equation}
\min_{\mathbf z}\quad
\frac{1}{R}
\sum_{i=1}^{m}\sum_{j=1}^{D_i}
c_{i,j}N_{i,j}d_{i,j}
Q\!\left(\sqrt{e_{i,j}z_{i,j}}\right)
\label{eq:app_awgn_digital_obj}
\end{equation}
subject to
\begin{equation}
\sum_{i=1}^{m}\sum_{j=1}^{D_i}
c_{i,j}N_{i,j}z_{i,j}
\leq \bar P C_m,
\qquad
z_{i,j}>0,\ \forall i,j,
\label{eq:app_awgn_digital_constraint}
\end{equation}
where $C_m=2Bt_m$ and
\begin{equation}
d_{i,j}
=
\frac{
r_i\beta_{i,j}\alpha_{i,j}\zeta_{i,j}K_{i,j}
}{
c_{i,j}N_{i,j}
},
\qquad
e_{i,j}
=
\frac{\eta_{i,j}h_i^2}{\sigma_i^2}.
\end{equation}
As in the analog case, a feasible bandwidth allocation can be recovered separately after obtaining $\mathbf z^{*}$.

For
$f_{i,j}(z)=Q(\sqrt{e_{i,j}z})$, we have
\begin{equation}
f'_{i,j}(z)
=
-\frac{\sqrt{e_{i,j}}}{2\sqrt{2\pi z}}
\exp\!\left(-\frac{e_{i,j}z}{2}\right)
<0
\end{equation}
and
\begin{equation}
\begin{aligned}
f''_{i,j}(z)
={}&
\frac{\sqrt{e_{i,j}}}{4\sqrt{2\pi}}
\exp\!\left(-\frac{e_{i,j}z}{2}\right)
\\
&\times
\left(
z^{-3/2}+e_{i,j}z^{-1/2}
\right)
>0.
\end{aligned}
\end{equation}
Therefore, the transformed problem is convex and its objective is decreasing in every $z_{i,j}$. Hence, the power constraint is active at the optimum:
\begin{equation}
\sum_{i=1}^{m}\sum_{j=1}^{D_i}
c_{i,j}N_{i,j}z_{i,j}^{*}
=
\bar P C_m.
\label{eq:app_awgn_digital_active}
\end{equation}

Applying the KKT stationarity condition and absorbing the common factor $R$ into the multiplier gives
\begin{equation}
\frac{d_{i,j}\sqrt{e_{i,j}}}
{2\sqrt{2\pi z_{i,j}}}
\exp\!\left(-\frac{e_{i,j}z_{i,j}}{2}\right)
=
\lambda.
\label{eq:app_awgn_digital_stationarity}
\end{equation}
Squaring both sides and rearranging yield
\begin{equation}
(e_{i,j}z_{i,j})
\exp(e_{i,j}z_{i,j})
=
\frac{d_{i,j}^{2}e_{i,j}^{2}}
{8\pi\lambda^{2}}.
\end{equation}
By the definition of the Lambert-$W$ function, the optimal
effective-energy allocation is
\begin{equation}
z_{i,j}^{*}
=
\frac{1}{e_{i,j}}
W\!\left(
\frac{d_{i,j}^{2}e_{i,j}^{2}}
{8\pi(\lambda^{*})^{2}}
\right),
\end{equation}
which proves \eqref{eq:awgn_digital_z_semiclosed_form}.

Finally, substituting $\mathbf z^{*}$ into
\eqref{eq:app_awgn_digital_active} gives
\begin{equation}
\sum_{i=1}^{m}\sum_{j=1}^{D_i}
\frac{c_{i,j}N_{i,j}}{e_{i,j}}
W\!\left(
\frac{d_{i,j}^{2}e_{i,j}^{2}}
{8\pi(\lambda^{*})^{2}}
\right)
=
\bar P C_m.
\label{eq:app_awgn_digital_lambda_eq}
\end{equation}
The left-hand side is monotone in $\lambda^{*}$, so the unique multiplier can be efficiently obtained by one-dimensional bisection. This completes the proof.

\section{Proof of Proposition
\ref{prop:analog_layer_snr_stopping_rule}}
\label{pro_pro3}

For brevity, we omit the layer indices $(i,j)$. Under Rayleigh fading, the received SNRs per transmission are i.i.d. exponential random variables with mean $\bar{\gamma}$. Hence, the accumulated SNR $S_k=\sum_{\ell=1}^{k}\gamma_\ell$ has PDF
\begin{equation}
f_{S_k}(s)
=
\frac{s^{k-1}}{\bar{\gamma}^{k}(k-1)!}
e^{-s/\bar{\gamma}},
\qquad s\geq0.
\end{equation}

Let $T=\min\{k:S_k\geq\Gamma\}$. For $k\geq2$ and
$s\geq\Gamma$, the joint density of $(S_T,T)$ is
\begin{equation}
\begin{aligned}
g_{S_T,T}(s,k)
&=
\int_0^\Gamma
f_{S_{k-1}}(u)f_{\gamma_k}(s-u)\,du
\\
&=
\frac{\Gamma^{k-1}}
{\bar{\gamma}^{k}(k-1)!}
e^{-s/\bar{\gamma}}.
\end{aligned}
\label{eq:joint_stopping_snr}
\end{equation}
For $k=1$, the same expression follows directly from the
exponential PDF. Summing over $k$ gives
\begin{equation}
\begin{aligned}
f_{S_T}(s)
&=
\frac{e^{-s/\bar{\gamma}}}{\bar{\gamma}}
\sum_{k=1}^{\infty}
\frac{(\Gamma/\bar{\gamma})^{k-1}}{(k-1)!}
\\
&=
\frac{1}{\bar{\gamma}}
e^{-(s-\Gamma)/\bar{\gamma}},
\qquad s\geq\Gamma.
\end{aligned}
\label{shift_exp}
\end{equation}

Integrating \eqref{eq:joint_stopping_snr} over $s$ yields
\begin{equation}
\Pr(T=k)
=
\frac{(\Gamma/\bar{\gamma})^{k-1}}{(k-1)!}
e^{-\Gamma/\bar{\gamma}}.
\end{equation}
Thus,
\begin{equation}
T-1\sim
\mathrm{Poisson}\!\left(\frac{\Gamma}{\bar{\gamma}}\right),
\qquad
\mathbb E[T]
=
1+\frac{\Gamma}{\bar{\gamma}}.
\end{equation}

Finally, by Proposition~\ref{lemma:analog_mapping},
\begin{equation}
\begin{aligned}
\frac{1}{LSNR}
&=
\mathbb E\!\left[\frac{1}{S_T}\right]
\\
&=
\int_\Gamma^\infty
\frac{e^{-(s-\Gamma)/\bar{\gamma}}}
{s\bar{\gamma}}\,ds
\\
&=
\frac{1}{\bar{\gamma}}
e^{\Gamma/\bar{\gamma}}
E_1\!\left(\frac{\Gamma}{\bar{\gamma}}\right),
\end{aligned}
\end{equation}
where $E_1(x)=\int_x^\infty e^{-t}/t\,dt$. Restoring the
indices $(i,j)$ proves \eqref{eq:E_LSNR}.

\section{Proof of Lemma~\ref{lem:convex_fading_penalty}}
\label{app:proof_convex_fading_penalty}

Let $t=T-1>0$ and $y(t)=e^tE_1(t)$. Then
\begin{equation}
\phi(T)=\sqrt{G(T)}
=
\sqrt{(t+1)y(t)}.
\end{equation}
Since $dt/dT=1$ and
$y'(t)=y(t)-1/t$, direct differentiation gives
\begin{equation}
\phi''(T)
=
\frac{\Phi(t,y(t))}
{4t^2(t+1)^{3/2}y(t)^{3/2}},
\label{eq:appendix_phi_second_derivative}
\end{equation}
where
\begin{equation}
\Phi(t,y)
=
t^2(t^2+4t+2)y^2
+2(t+1)y-(t+1)^2.
\end{equation}

The denominator in
\eqref{eq:appendix_phi_second_derivative} is positive.
Moreover, $\Phi(t,y)$ is strictly increasing in $y$ for
$t>0$, since
\begin{equation}
\frac{\partial\Phi(t,y)}{\partial y}
=
2t^2(t^2+4t+2)y+2(t+1)>0.
\end{equation}
Using the continued-fraction lower bound
\begin{equation}
e^tE_1(t)
\geq
\frac{t+3}{t^2+4t+2},
\qquad t>0,
\end{equation}
we obtain
\begin{equation}
\Phi(t,y(t))
\geq
\Phi\!\left(
t,\frac{t+3}{t^2+4t+2}
\right)
=
\frac{4}{t^2+4t+2}>0.
\end{equation}
Therefore, $\phi''(T)>0$ for $T>1$, proving that
$\phi(T)=\sqrt{G(T)}$ is strictly convex on $(1,\infty)$.

\section{Proof of Proposition
\ref{prop:digital_layer_snr_stopping_rule}}
\label{pro_pro4}

For brevity, we omit the layer indices $(i,j)$. For a given
stopping SNR $\gamma$, the instantaneous BER is approximated by
\begin{equation}
\widehat P_b(\gamma)
=
KQ\!\left(\sqrt{\eta\gamma}\right).
\end{equation}
Using the shifted exponential distribution derived in
\eqref{shift_exp}, the average BER is
\begin{equation}
P_b
=
\frac{K}{\bar{\gamma}}
\int_{\Gamma}^{\infty}
Q\!\left(\sqrt{\eta\gamma}\right)
e^{-(\gamma-\Gamma)/\bar{\gamma}}\,d\gamma.
\label{eq:average_ber_integral}
\end{equation}

By Craig's formula,
\begin{equation}
Q(x)
=
\frac{1}{\pi}
\int_{0}^{\pi/2}
\exp\!\left(
-\frac{x^2}{2\sin^2\theta}
\right)d\theta.
\end{equation}
Substituting it into \eqref{eq:average_ber_integral} and
exchanging the order of integration give
\begin{equation}
P_{b} =
    \frac{K}{\pi \bar{\gamma}}
    e^{\Gamma/\bar{\gamma}}
    \int_{0}^{\pi/2}
    \int_{\Gamma}^{\infty}
    \exp\!\left[
    -\left(
    \frac{\eta}{2\sin^2\theta}
    +\frac{1}{\bar{\gamma}}
    \right)\gamma
    \right]
    d\gamma\,d\theta.
\end{equation}
Evaluating the inner integral yields
\begin{equation}
\begin{aligned}
P_b
={}&
\frac{K}{\pi\bar{\gamma}}
e^{\Gamma/\bar{\gamma}}
\int_{0}^{\pi/2}
\frac{
\exp\!\left[
-\left(
\frac{\eta}{2\sin^2\theta}
+\frac{1}{\bar{\gamma}}
\right)\Gamma
\right]
}{
\frac{\eta}{2\sin^2\theta}
+\frac{1}{\bar{\gamma}}
}
d\theta
\\
={}&
\frac{K}{\pi}
\int_{0}^{\pi/2}
\frac{
\exp\!\left(
-\frac{\eta\Gamma}{2\sin^2\theta}
\right)
}{
1+\frac{\eta\bar{\gamma}}{2\sin^2\theta}
}
d\theta.
\end{aligned}
\label{eq:average_ber_craig}
\end{equation}

Let
\begin{equation}
b=\frac{\eta\Gamma}{2},
\qquad
c=\frac{\eta\bar{\gamma}}{2}.
\end{equation}
Then \eqref{eq:average_ber_craig} becomes
\begin{equation}
\begin{aligned}
P_b
={}&
\frac{K}{\pi}
\int_{0}^{\pi/2}
\frac{\sin^2\theta}{\sin^2\theta+c}
e^{-b/\sin^2\theta}\,d\theta
\\
={}&
\frac{K}{\pi}
\int_{0}^{\pi/2}
e^{-b/\sin^2\theta}\,d\theta
-
\frac{Kc}{\pi}
\int_{0}^{\pi/2}
\frac{e^{-b/\sin^2\theta}}
{\sin^2\theta+c}\,d\theta.
\end{aligned}
\label{eq:average_ber_decomposition}
\end{equation}
Using the integral identities
\begin{equation}
\frac{1}{\pi}
\int_{0}^{\pi/2}
e^{-b/\sin^2\theta}\,d\theta
=
Q\!\left(\sqrt{2b}\right)
\end{equation}
and
\begin{equation}
\frac{c}{\pi}
\int_{0}^{\pi/2}
\frac{e^{-b/\sin^2\theta}}
{\sin^2\theta+c}\,d\theta
\quad =
\sqrt{\frac{c}{c+1}}
e^{b/c}
Q\!\left(
\sqrt{2b\left(1+\frac{1}{c}\right)}
\right),
\end{equation}
we obtain
\begin{equation}
P_b
={}
KQ\!\left(\sqrt{2b}\right)
-
K\sqrt{\frac{c}{c+1}}
e^{b/c}
Q\!\left(
\sqrt{2b\left(1+\frac{1}{c}\right)}
\right).
\end{equation}
Finally, substituting
$b=\eta\Gamma/2$ and $c=\eta\bar{\gamma}/2$ gives
\begin{equation}
P_b
={}
KQ\!\left(\sqrt{\eta\Gamma}\right)
-
K\sqrt{
\frac{\eta\bar{\gamma}}
{\eta\bar{\gamma}+2}
}
e^{\Gamma/\bar{\gamma}}
Q\!\left(
\sqrt{
(\eta\bar{\gamma}+2)
\frac{\Gamma}{\bar{\gamma}}
}
\right).
\end{equation}
Restoring the indices $(i,j)$ proves
\eqref{eq:lsnr_rayleigh_digital}.

}

\bibliographystyle{IEEEtran}
\bibliography{bib-base}

\vfill

\end{document}